\documentclass[trackchanges,twocolumn]{aastex701}
\usepackage{graphicx}
\usepackage{amsmath}
\usepackage{amssymb}
\usepackage{xcolor}

\newcommand{\manuscriptfigure}[2]{%
  \includegraphics[width=#1]{#2}}
\begin{document}

\title{Evolving X-ray Foreground Absorption and Synchrotron Self-Absorption in the First Two Pulses of GRB 250704B}

\author[0009-0003-0474-7099]{Suo-Ning Wang}
\affiliation{School of Astronomy and Space Science, Nanjing University, Nanjing 210093, China}
\affiliation{Key Laboratory of Modern Astronomy and Astrophysics (Nanjing University), Ministry of Education, China}
\email[show]{602024260014@smail.nju.edu.cn}

\author[0000-0003-4111-5958]{Bin-Bin Zhang}
\affiliation{School of Astronomy and Space Science, Nanjing University, Nanjing 210093, China}
\affiliation{Key Laboratory of Modern Astronomy and Astrophysics (Nanjing University), Ministry of Education, China}
\email[show]{bbzhang@nju.edu.cn}

\author[0000-0002-5596-5059]{Yi-Han Iris Yin}
\affiliation{Hong Kong Institute for Astronomy and Astrophysics, University of Hong Kong, Pokfulam Road, Hong Kong, China}
\affiliation{Department of Physics, University of Hong Kong, Pokfulam Road, Hong Kong, China}
\email[hide]{iris.yh.yin@connect.hku.hk}

\author[0009-0009-2083-1999]{Run-Chao Chen}
\affiliation{School of Astronomy and Space Science, Nanjing University, Nanjing 210093, China}
\affiliation{Key Laboratory of Modern Astronomy and Astrophysics (Nanjing University), Ministry of Education, China}
\email[hide]{chrczxx@smail.nju.edu.cn}

\author[0000-0001-5012-2362]{Rong-Feng Shen}
\affiliation{School of Physics and Astronomy, Sun Yat-sen University, Zhuhai 519082, China}
\email[hide]{shenrf3@mail.sysu.edu.cn}

\author[0000-0002-9725-2524]{Bing Zhang}
\affiliation{Hong Kong Institute for Astronomy and Astrophysics, University of Hong Kong, Pokfulam Road, Hong Kong, China}
\affiliation{Department of Physics, University of Hong Kong, Pokfulam Road, Hong Kong, China}
\email[hide]{bzhang1@hku.hk}

\begin{abstract}
GRB~250704B exhibited two gamma-ray pulses during its initial prompt emission, but only the second pulse had a detected soft X-ray counterpart. Extrapolating the Pulse~1 gamma-ray spectrum into soft X-rays overpredicts the observational upper limits. We investigate evolving foreground absorption and synchrotron self-absorption (SSA) as possible explanations. In our illustrative foreground model, the reference column decreases by a factor of 40 between $t=0.2$ and $0.8$~s, while the effective absorbing column decreases by a factor of 300, from $6.75\times10^{23}$ to $2.25\times10^{21}$~cm$^{-2}$. The resulting single-epoch spectra place the predicted Pulse~1 fluxes below all three EP-WXT upper limits while allowing Pulse~2 to remain detectable. However, neither the absorber's origin nor the physical basis for its large adopted initial column, $N_{\rm H,0}=6.0\times10^{24}$~cm$^{-2}$, is established; whether sufficient material can survive jet breakout while permitting gamma-ray escape also remains uncertain. For SSA with $\sigma=50$ and a shell separation of $0.5$~ms, only the frequency ordering $\nu_{\rm m}<\nu_{\rm a}<\nu_{\rm p}$ permits an exact 6~keV break consistent with both the photospheric and internal-shock radius constraints. Illustrative synchrotron and synchrotron self-Compton spectra satisfy the soft X-ray upper limits, although the latter is marginal. Both SSA solutions depend sensitively on magnetization and shell separation. Our results highlight the potential of subsecond multiband spectral evolution to probe the physical processes connecting short GRBs to their soft X-ray counterparts.

\end{abstract}


\section{Introduction}
\label{sec:introduction}

Extragalactic fast X-ray transients (EFXTs), once known only
from isolated detections
\citep{2022A&A...663A.168Q,2023A&A...675A..44Q}, are now
being discovered in growing numbers through the sensitive,
wide-field soft X-ray monitoring provided by the
\textit{Einstein Probe} (EP) mission
\citep{2025SCPMA..6839501Y}. Their associations with
gamma-ray bursts (GRBs) provide important constraints on
their progenitors. Soft X-ray light curves can contain early
or extended emission that is weak or absent in the gamma-ray
band. EP240315a, for example, exhibited a substantially
longer and more complex light curve in soft X-rays than in
gamma rays, with early and extended emission not fully
captured at higher energies \citep{2025NatAs...9..564L}.
Meanwhile, the associations of EP240414a
\citep{2025ApJ...981...48B,2025ApJ...978L..21S,
2025ApJ...982L..47V,2025ApJ...985...21Z} and EP250108a
\citep{2025ApJ...988L..14E,2025ApJ...988L..60S,
2025arXiv250417034L} with broad-lined Type Ic supernovae
support a massive-star origin for these events. These
associations motivate models involving interactions between
weak or choked jets and the surrounding material. They also
raise the question of whether neutron star mergers---an
established GRB progenitor channel, as demonstrated by
GW170817/GRB~170817A
\citep{2017PhRvL.119p1101A,2017NatAs...1..791C,
2017Sci...358.1565E,2017ApJ...848L..14G,
2017Natur.551...80K,2017ApJ...848L..15S,
2018NatCo...9..447Z}---contribute to the EFXT population.

Theoretical studies have suggested that post-merger remnants
can power X-ray transients lasting much longer than the brief
gamma-ray emission of short GRBs
\citep{2014MNRAS.438..240G,2021GReGr..53...59S}. In such
scenarios, the X-ray emission need not be confined to the
conventional $\lesssim 2$~s gamma-ray duration used to
classify short GRBs, making X-ray duration alone an
unreliable diagnostic of a merger origin. Counterpart
searches and host-galaxy studies therefore provide important
complementary tests of this scenario, although the merger
interpretation of individual candidates remains inconclusive
\citep{2019Natur.568..198X,2025A&A...695A.279Q}. The extent
to which neutron star mergers contribute to the EFXT
population, and the physical processes governing the soft
X-ray emission of EFXTs, thus remain open questions.

The association of the short, merger-type GRB~250704B with
EP250704a enables a direct comparison of gamma-ray and soft
X-ray emission from the same event. GRB~250704B was detected
by the Gamma-Ray Burst Monitor (GRM) aboard the Space-based
multi-band astronomical Variable Objects Monitor (SVOM)
\citep{2025GCN.40940....1S}, Insight-HXMT
\citep{2025GCN.40978....1W}, and Konus-Wind
\citep{2025GCN.40972....1F}, while EP250704a was discovered
by the Wide-field X-ray Telescope (WXT) aboard EP
\citep{2025GCN.40941....1L}. The short gamma-ray duration
of GRB~250704B ($T_{90}\approx0.4$~s), its prompt-emission
properties, and stringent limits on any accompanying
supernova collectively support a merger origin. In
contrast, the associated soft X-ray emission lasts
approximately 560~s and exhibits variability and spectral
evolution indicative of sustained central-engine activity
\citep{2026arXiv260114137L}.

During the initial prompt emission, GRB~250704B
exhibits two distinct gamma-ray pulses, hereafter Pulse~1
and Pulse~2. The initial X-ray spike of EP250704a coincides
only with Pulse~2, while no significant soft X-ray
counterpart is detected during Pulse~1. Joint spectral
analysis supports a common origin for Pulse~2 and the X-ray
spike. In contrast, extrapolating the gamma-ray spectrum of
Pulse~1 into the soft X-ray band, after applying the adopted
Galactic and host-galaxy absorption, predicts emission
exceeding the observational upper limits
\citep{2026arXiv260114137L}. This raises a specific
question: what suppresses the soft X-ray emission of
Pulse~1 while allowing that of Pulse~2 to emerge on a
subsecond timescale?

Galactic and host galaxy absorption can attenuate soft X-rays
\citep{2012MNRAS.424.2392K}, but these large-scale components
are effectively constant over the interval between Pulses~1
and 2. If the adopted intrinsic soft X-ray extension is
retained, an additional foreground screen with rapidly
declining opacity offers one possible explanation. The
relevant requirement is selective attenuation: the screen
must suppress soft X-rays while allowing the observed
gamma-ray signal to escape. Photoelectric absorption can
provide a strong energy dependence when bound electrons
remain, but weak gamma-ray photoelectric absorption alone
does not guarantee transparency to scattering. The physical
origin of such a screen, however, has not been established;
in particular, it should not automatically be identified
with the merger ejecta or with material entrained by the jet.
Moreover, jet clearing makes the presence of a sufficient
foreground column particularly difficult to explain, even in
a merger scenario.

In this study, we begin by examining how a decline in the
effective column changes the soft X-ray transmission. We
multiply the adopted cutoff smoothly broken power-law
(CSBPL) spectra by the fixed Galactic and host-galaxy
transmission components and by an additional,
time-dependent photoelectric transmission. The reference
screen column and scalar opacity correction describe the
attenuation phenomenologically; expansion and ionization
may contribute to the evolution of the effective column,
but their effects are included only through the adopted
parameters. At sufficiently high column
densities, the same screen that absorbs soft X-rays can
also Compton scatter gamma rays. We therefore consider
the combined effects of photoelectric absorption and
Compton scattering. We then consider an intrinsic turnover as a
competing explanation. Specifically, we examine synchrotron
self-absorption (SSA) in a magnetized outflow by testing
whether the emission radius required for a trial 6~keV SSA
break in Pulse~1 is consistent with the radius constraints
imposed by the baryonic photosphere and the internal-shock
scenario.

This Letter is organized as follows. Section~\ref{sec:model}
defines the foreground-screen prescription and illustrates
how its evolving opacity produces spectral evolution.
Section~\ref{sec:application} applies this prescription to
the published pulse spectra.
Section~\ref{sec:ssa}
examines the SSA alternative and the model-dependent
constraints on its parameter space.
Section~\ref{sec:conclusions} summarizes our conclusions
and discusses their implications.
Appendix~\ref{app:scattering} examines the physical
requirements for the foreground screen and tests whether
Compton scattering of a common incident spectrum could
account for the observed differences between the pulses.

\section{Time-dependent absorption and Compton scattering model}
\label{sec:model}

\begin{figure*}[htbp]
\centering
\includegraphics[width=0.95\textwidth]{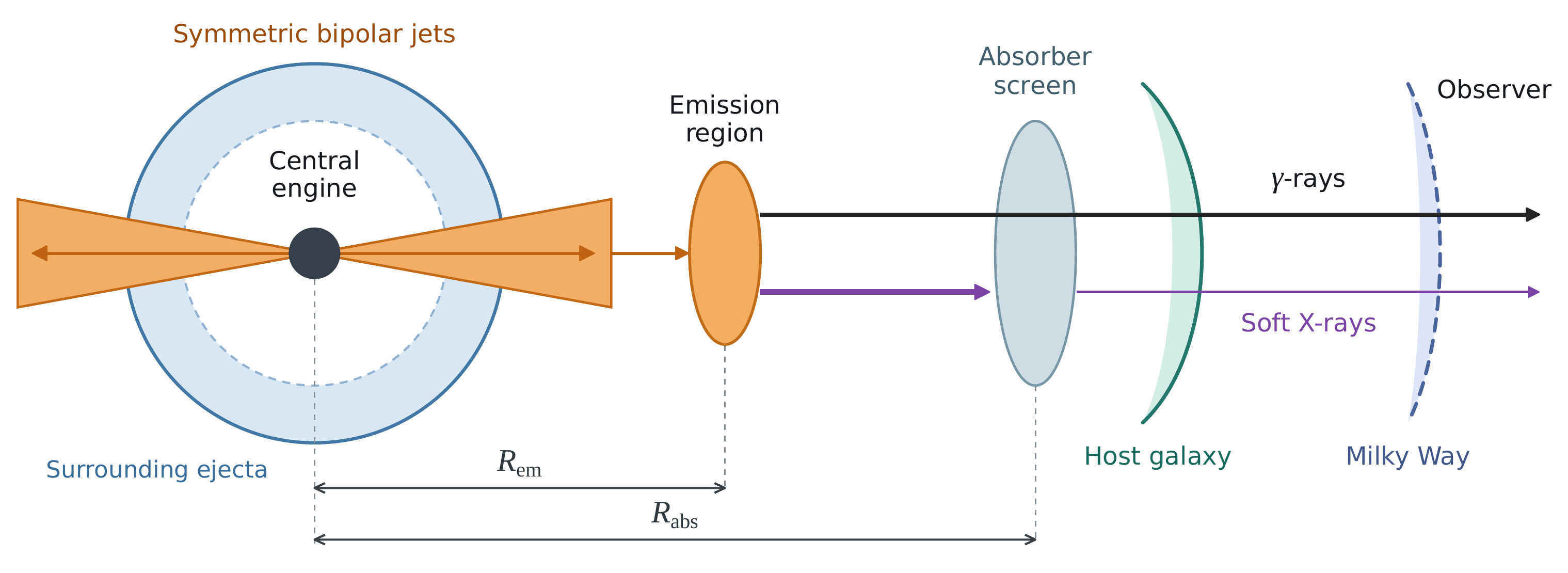}
\caption{Schematic illustration of the foreground-absorption
geometry. A bipolar jet propagates through the surrounding
ejecta in the merger environment. The orange ellipse denotes
the common emission region for soft X-rays and gamma rays,
while the blue-gray ellipse denotes the absorber screen
along the line of sight to the observer. At sufficiently high
column densities, both photoelectric absorption of soft X-rays
and Compton scattering of gamma rays can be significant
in the same material.
The emission radius
$R_{\rm em}$ and the absorber radius $R_{\rm abs}$ are both
measured from the central engine, with
$R_{\rm abs}>R_{\rm em}$. The green solid and blue dashed
arcs represent absorption by the interstellar medium of
the host galaxy and the Milky Way, respectively.
Black and purple arrows denote gamma rays and soft X-rays,
respectively. The thinner purple segment beyond the
screen illustrates soft X-ray attenuation.
Gamma-ray escape is additionally subject to the scattering
constraints discussed in the text. The origin of the
additional absorbing material remains unknown.
The schematic is not to scale.}
\label{fig:screen_geometry}
\end{figure*}

Figure~\ref{fig:screen_geometry} illustrates the foreground
absorption geometry. A bipolar jet emerges from the merger
environment, and the soft X-rays and gamma rays originate
from a common emission region located along the jet at
radius $R_{\rm em}$, beyond the surrounding ejecta. An
absorbing screen lies farther out along the line of sight at
radius $R_{\rm abs}$. Both radii are measured from the
central engine; the foreground geometry therefore requires
$R_{\rm abs}>R_{\rm em}$. The radiation then passes through
the interstellar medium of the host galaxy and the Milky Way
before reaching the observer. Galactic and host-galaxy
absorption are taken to be constant on prompt-emission
timescales, while the opacity of the additional foreground
screen evolves with time.

When applying the multiplicative transmission, we assume
that the screen fully covers the projected emission region.
We do not identify the absorber with the merger ejecta,
and its origin, composition, and actual radius remain
unknown. The screen must substantially attenuate the soft
X-rays without obscuring the observed gamma rays. Whether
it can satisfy the latter condition also depends on
Compton scattering, which we consider below.

The screen is characterized by a hydrogen-equivalent
reference column, $N_{\rm H,scr}$, and an effective column,
$N_{\rm H,eff}=N_{\rm H,scr}(1-f_{\rm ion,total})$,
obtained by applying the opacity correction. These
quantities parameterize photoelectric attenuation; they do
not specify the hydrogen abundance or an ejecta mass.
Galactic and host-galaxy absorption are treated as separate,
fixed components.

Let $t$ denote an observer-frame model time measured from
a chosen reference origin, and let $t_0>0$ denote the
initial epoch of the modeled screen evolution. The
prescription is defined only for $t\geq t_0$. Neither the
time origin nor $t_0$ is necessarily the physical start of
expansion or the merger time.

\subsection{Intrinsic prompt-emission spectrum}
\label{subsec:intrinsic_spectrum}
We describe the intrinsic photon spectrum using a smoothly
broken power law with an exponential cutoff (CSBPL).
The index $i$ labels an emission episode when more than
one intrinsic spectrum is considered:
\begin{equation}
\begin{aligned}
N_i(E)
={}&K_i E_{{\rm b},i}^{\alpha_{1,i}}
\left[
\left(\frac{E}{E_{{\rm b},i}}\right)^{-n\alpha_{1,i}}
+
\left(\frac{E}{E_{{\rm b},i}}\right)^{-n\alpha_{2,i}}
\right]^{-1/n}
\\
&\times
\exp\left(-\frac{E}{E_{{\rm c},i}}\right).
\end{aligned}
\label{eq:csbpl}
\end{equation}
In Equation~(\ref{eq:csbpl}), $E$, $E_{{\rm b},i}$, and
$E_{{\rm c},i}$ are observer-frame energies expressed as
numerical values in keV, with an implicit reference energy
of 1~keV. The parameters $E_{{\rm b},i}$ and
$E_{{\rm c},i}$ denote the break and exponential cutoff
energies, respectively, while $\alpha_{1,i}$ and
$\alpha_{2,i}$ are the photon indices below and above the
break, and $n$ controls the smoothness of the transition.
With the numerical-energy convention used here,
both $N_i(E)$ and $K_i$ have units of
$\mathrm{ph\,cm^{-2}\,s^{-1}\,keV^{-1}}$. The coefficient
$K_i$ is not the flux density at the break.
For the illustrative spectra we adopt $n=5.38$
\citep{2018A&A...613A..16R}.

When the peak of $E^2N_i(E)$ lies sufficiently above the
break, the peak energy is approximately
\begin{equation}
E_{{\rm p},i}\simeq
(2+\alpha_{2,i})E_{{\rm c},i}.
\label{eq:csbpl_peak}
\end{equation}
The peak parameter $E_{{\rm p},i}$ in this approximation
need not equal the numerical maximum of the full
$E^2N_i(E)$ spectrum, especially when the peak lies close
to the break. In the illustrative calculations below, the
intrinsic spectral shape and normalization are held fixed
to isolate the effect of radiative transfer.

\subsection{Photoelectric absorption}
\label{subsec:photoelectric_absorption}
Photoelectric absorption occurs when an atom or ion
absorbs a photon and ejects a bound electron. Neglecting
ion recoil, the kinetic energy of the photoelectron
equals the photon energy minus the electron's binding
energy. When the photon energy exceeds the ionization
threshold of a given shell, electrons in that shell
can also absorb photons, producing a sharp increase
in the cross section known as an absorption edge.
\subsubsection{Photoelectric absorption cross section}
\label{subsec:cross_section}

We adopt the hydrogen-equivalent photoelectric cross section
for neutral gas from \citet{1983ApJ...270..119M}:
\begin{equation}
\sigma_{\rm pe}(E_{\rm scr})
=
(c_0+c_1E_{\rm scr}+c_2E_{\rm scr}^2)E_{\rm scr}^{-3}
\times10^{-24}~{\rm cm}^{2},
\label{eq:sigma}
\end{equation}
where $E_{\rm scr}$ is the photon energy in the screen rest
frame, expressed as a numerical value in keV. The
coefficients $c_0$, $c_1$, and $c_2$ are specified for 14
energy intervals covering 0.03--10~keV. For
$E_{\rm scr}>10$~keV, we extrapolate the photoelectric
cross section using the coefficients of the highest-energy
interval (8.331--10~keV) in Table~2 of
\citet{1983ApJ...270..119M}:
\begin{equation}
\sigma_{\rm pe}(E_{\rm scr})
=
(701.2+25.2E_{\rm scr})E_{\rm scr}^{-3}
\times10^{-24}~{\rm cm}^{2}.
\label{eq:sigma_high_energy}
\end{equation}
For a stationary screen in the source frame, the
transition to this high-energy extension at 10~keV in the
screen rest frame occurs at $10/(1+z)$~keV in the observer
frame (approximately 6.67~keV for the illustrative
redshift $z=0.5$). This transition is a boundary of the
adopted cross-section prescription, not a physical spectral
break or the SSA break considered in
Section~\ref{sec:ssa}. We use the extension solely to
evaluate the reference photoelectric attenuation and do not
regard it as a complete high-energy opacity model.

Because the screen composition and charge states are
unknown, we use the neutral-gas cross section as a reference
law and $N_{\rm H,eff}(t)$ to scale its amplitude.
Consequently, this treatment does not track changes in
individual absorption edges. We apply the Morrison--McCammon prescription only to the
additional screen; the Galactic and host-galaxy absorption is
treated separately using the smooth reference law introduced
in Section~\ref{subsec:observed_spectrum}.

\subsubsection{Phenomenological screen-column evolution}
\label{subsec:screen_column}
For a conserved mass distributed over a fixed solid angle,
the mass column of an expanding layer scales as
\begin{equation}
\Sigma_{\rm scr}\propto R_{\rm abs}^{-2}
\propto t_{\rm age}^{-2},
\label{eq:homologous_column}
\end{equation}
where the last proportionality assumes free expansion with
$R_{\rm abs}\propto t_{\rm age}$ and $t_{\rm age}>0$.
This scaling motivates, but does not uniquely determine, the
following column history as a function of the observer-frame
model time $t$:
\begin{equation}
N_{\rm H,scr}(t)=
\begin{cases}
N_{\rm H,0}(t/t_0)^{-\beta_{\rm early}},
 &t_0\leq t\leq t_{\rm break},\\[0.6em]
N_{\rm H,break}(t/t_{\rm break})^{-\beta_{\rm late}},
 &t>t_{\rm break},
\end{cases}
\label{eq:NH_time}
\end{equation}
where continuity at $t_{\rm break}$ requires
\begin{equation}
N_{\rm H,break}=N_{\rm H,0}
(t_{\rm break}/t_0)^{-\beta_{\rm early}}.
\label{eq:NH_break}
\end{equation}
An early index $\beta_{\rm early}>2$ permits a faster
decline than the free-expansion scaling and may represent
redistribution of material along the line of sight.
A late index $\beta_{\rm late}=2$ is motivated by expansion.
The indices and the transition time $t_{\rm break}$ are
parameters of the adopted history in $t$; they determine
neither a clearing mechanism nor a physical expansion age.
The prescription is applied only for $t\geq t_0$.

$N_{\rm H,scr}$ denotes the column before the scalar
correction. The photoelectric transmission depends on its
product with the residual-opacity factor.

\subsubsection{Photoionization}
\label{subsec:ionization}
\label{subsec:screen_evolution}

Time-dependent calculations have shown that GRB irradiation
can reduce soft X-ray opacity during prompt emission
\citep{2001MNRAS.325L..19L,2002MNRAS.330..383L,
2002ApJ...580..261P}.
  
We describe the decline in photoelectric opacity by a set
of corrections with independently specified onset times.
The number of corrections need not match the number of
emission episodes. We write the $i$th correction\footnote{The
empirical quantity $f_{{\rm ion},i}$ describes a fractional
reduction in opacity and does not measure the physical
ionization fraction.} as
\begin{equation}
f_{{\rm ion},i}(t)=
\begin{cases}
0,
& t<t_{{\rm on},i},
\\[0.5em]
\displaystyle
\min\left[
a_i,\,
\epsilon_i
\frac{t-t_{{\rm on},i}}{t_{{\rm ion},i}}
\right],
& t\geq t_{{\rm on},i}
\end{cases}.
\label{eq:fion_component}
\end{equation}
The onset time $t_{{\rm on},i}$ and reference timescale
$t_{{\rm ion},i}>0$ are both expressed in the observer
frame. Both quantities are parameters of the prescribed
opacity history; in particular, $t_{{\rm ion},i}$ is a
reference timescale rather than a calculated physical
ionization time. The dimensionless parameter
$\epsilon_i\geq0$ controls the increase in
$f_{{\rm ion},i}$ per reference timescale, while
$0\leq a_i<1$ sets its saturation value. Thus, before
saturation, the growth rate is
$\epsilon_i/t_{{\rm ion},i}$, and the time required to reach
saturation after onset is
\begin{equation}
t_{{\rm sat},i}-t_{{\rm on},i}
=
\frac{a_i t_{{\rm ion},i}}{\epsilon_i},
\qquad \epsilon_i>0.
\label{eq:ionization_saturation_time}
\end{equation}

For $\epsilon_i=0$ and $a_i>0$, the contribution remains
zero and never reaches saturation. For positive growth
rates, each contribution rises linearly to its cap and
remains constant thereafter. The prescription is tied
neither to the measured illumination interval nor to the
accumulated photon dose, so any growth beyond that interval
is an assumption. We do not calculate distance dilution,
self-shielding, propagation delays, or ionization and
recombination timescales. The persistence of the reduced
opacity is therefore also assumed.

For the illustrative model, we use two terms. Applying the
second correction to the opacity remaining after the first
gives
\begin{equation}
f_{\rm ion,total}(t)
=
1-
\left[1-f_{{\rm ion},1}(t)\right]
\left[1-f_{{\rm ion},2}(t)\right].
\label{eq:fion_total}
\end{equation}
When both contributions reach saturation,
\begin{equation}
f_{\rm ion,total}^{\rm max}
=
1-(1-a_1)(1-a_2).
\label{eq:fion_total_max}
\end{equation}
This maximum is attained when both contributions reach their
caps; if $\epsilon_i=0$ and $a_i>0$, the corresponding cap
is not reached.

The effective absorbing column is then
\begin{equation}
\begin{aligned}
N_{\rm H,eff}(t)
&=
N_{\rm H,scr}(t)
\left[1-f_{\rm ion,total}(t)\right]
\\
&=
N_{\rm H,scr}(t)
\left[1-f_{{\rm ion},1}(t)\right]
\left[1-f_{{\rm ion},2}(t)\right].
\end{aligned}
\label{eq:NH_eff}
\end{equation}
At each time the effective column has the lower bound
\begin{equation}
N_{\rm H,eff}^{\rm min}(t)
=
(1-a_1)(1-a_2)N_{\rm H,scr}(t),
\label{eq:NH_eff_min}
\end{equation}
which gives a maximum reduction factor at fixed reference column of
\begin{equation}
\frac{N_{\rm H,scr}(t)}
     {N_{\rm H,eff}^{\rm min}(t)}
=
\frac{1}{(1-a_1)(1-a_2)}.
\label{eq:max_ionization_reduction}
\end{equation}
The residual opacity may represent incomplete ionization,
nonuniform illumination, or shielded material.

This scalar correction changes the amplitude of the
reference absorption law while leaving its energy dependence
unchanged. It does not model changes in individual
absorption edges, including their shifts or disappearance,
which would require a calculation of the ionic populations
\citep{1996ApJ...465..487V,2001MNRAS.325L..19L,
2002ApJ...580..261P}.

\begin{figure*}[htbp]
\centering
\includegraphics[width=1.5\columnwidth]{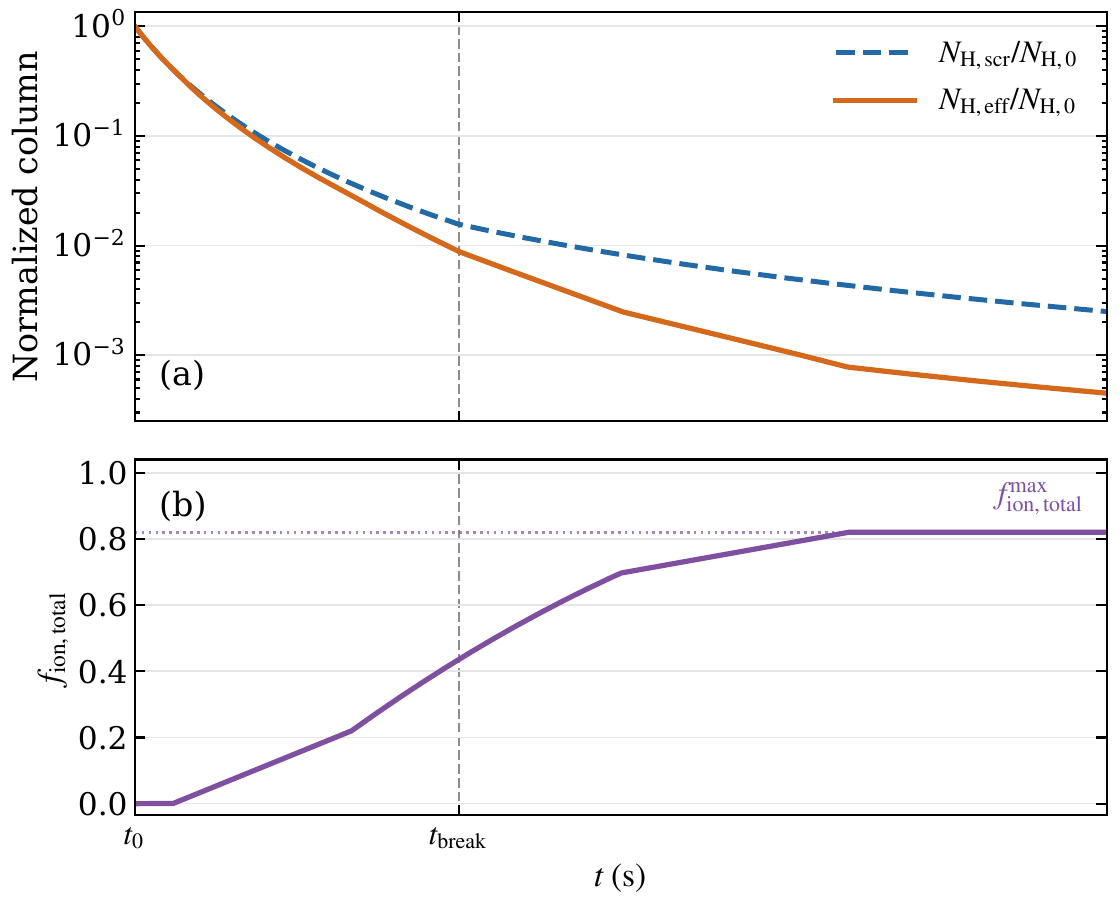}
\caption{Evolution of the illustrative absorption model.
(a) Reference (blue dashed) and effective (orange solid)
screen columns, normalized to $N_{\rm H,0}$.
(b) Cumulative opacity reduction $f_{\rm ion,total}$
(purple solid), with its saturation value (horizontal
dotted line). The vertical dashed line marks $t_{\rm break}$.
The effective column refers only to the screen contribution;
the fixed Galactic and host-galaxy absorption components are
excluded. The plotted quantities describe the adopted model
history rather than measured columns or ionic fractions.}
\label{fig:opacity_evolution}
\end{figure*}

To illustrate how the opacity reduction affects the
evolving screen, we combine Equation~(\ref{eq:NH_eff})
with the column evolution in Section~\ref{subsec:screen_column}.
For Figure~\ref{fig:opacity_evolution}, we adopt an
initial screen column of
$N_{\rm H,0}=6.0\times10^{24}~{\rm cm}^{-2}$ and the
following parameters for the column-density evolution:
\begin{equation}
\begin{aligned}
t_0 &= 0.1~{\rm s}, &
t_{\rm break} &= 0.5~{\rm s},\\
\beta_{\rm early} &= 3, &
\beta_{\rm late} &= 2.
\end{aligned}
\label{eq:application_NH_parameters}
\end{equation}
Equation~(\ref{eq:NH_break}) then yields
$N_{\rm H,break}=4.8\times10^{22}$~cm$^{-2}$.

For the opacity corrections in Equation~(\ref{eq:fion_total}),
we adopt
\begin{equation}
\begin{aligned}
t_{{\rm on},1} &= 0.1~{\rm s}, &
t_{{\rm on},2} &= 0.35~{\rm s},\\
t_{{\rm ion},1} &= 0.03~{\rm s}, &
t_{{\rm ion},2} &= 0.03~{\rm s},\\
\epsilon_1 &= 0.03, &
\epsilon_2 &= 0.04,\\
a_1 &= 0.70, &
a_2 &= 0.70.
\end{aligned}
\label{eq:application_ion_parameters}
\end{equation}

As the opacity decreases, $N_{\rm H,eff}$ declines faster
than $N_{\rm H,scr}$ (Figure~\ref{fig:opacity_evolution}).
For $a_1=a_2=0.70$, the cumulative reduction saturates
at $f_{\rm ion,total}^{\rm max}=0.91$. The effective
column then remains a factor of 11.1 below the reference
column.

\subsubsection{Transmitted spectrum}
\label{subsec:observed_spectrum}
For the photoelectric-only reference, the total attenuation
factor includes Galactic absorption, time-independent
host-galaxy absorption in the source frame, and absorption
by the evolving additional screen:
\begin{equation}
\mathcal{A}(E,t)
=
\exp\left[
-\tau_{\rm gal}(E)
-\tau_{\rm host}(E)
-\tau_{\rm scr}(E,t)
\right],
\label{eq:absorption_factor}
\end{equation}
with
\begin{align}
\tau_{\rm gal}(E)
&=
-\ln T_{\rm gal}(E),
\label{eq:tau_gal}
\\
\tau_{\rm host}(E)
&=
-\ln T_{\rm host}(E),
\label{eq:tau_host}
\\
\tau_{\rm scr}(E,t)
&=
N_{\rm H,eff}(t)
\sigma_{\rm pe}\!\left[(1+z)E\right].
\label{eq:tau_screen}
\end{align}

For the illustrative spectra, the fixed Galactic and
host-galaxy transmissions are approximated by the smooth
foreground cross section
\begin{equation}
\sigma_{\rm fg}(E)=10^{-22}
\left(\frac{E}{1~{\rm keV}}\right)^{-2.6}~{\rm cm}^{2},
\label{eq:smooth_foreground}
\end{equation}
such that $T_{\rm gal}(E)=\exp[-N_{\rm H,gal}\sigma_{\rm fg}(E)]$
and $T_{\rm host}(E)=\exp[-N_{\rm H,host}\sigma_{\rm fg}((1+z)E)]$.
For the representative short-GRB example, we adopt
\begin{equation}
\begin{aligned}
N_{\rm H,gal}&=1.0\times10^{21}~{\rm cm}^{-2},\\
N_{\rm H,host}&=2.5\times10^{21}~{\rm cm}^{-2},\\
z&=0.5.
\end{aligned}
\label{eq:illustrative_foreground_columns}
\end{equation}

The adopted host column is representative of the mean
logarithmic intrinsic X-ray column density of short GRBs
with measured absorption and redshift,
$\log_{10}(N_{\rm H,host}/{\rm cm}^{-2})\simeq21.4$
\citep{2019A&A...625A...6A}. The local screen is assumed
to be stationary in the source frame, so that its
photoelectric cross section is evaluated at
$E_{\rm scr}=(1+z)E$.

In the absence of scattering, the observed spectral
energy distribution is
\begin{equation}
\left[\nu F_{\nu,i}(E,t)\right]_{\rm obs}
=C_{\rm keV}E^2N_i(E)\mathcal{A}(E,t),
\label{eq:final_spectrum}
\end{equation}
where $F_{\nu,i}$ is the flux density at frequency
$\nu=E/h$, $h$ is Planck's constant, and
$C_{\rm keV}=1.60218\times10^{-9}~{\rm erg\,keV^{-1}}$
converts keV to erg.

The effects of Compton scattering on the transmitted
spectrum are discussed in
Section~\ref{subsec:joint_transfer}.

\begin{figure*}[htbp]
    \centering
    \includegraphics[width=0.95\textwidth]{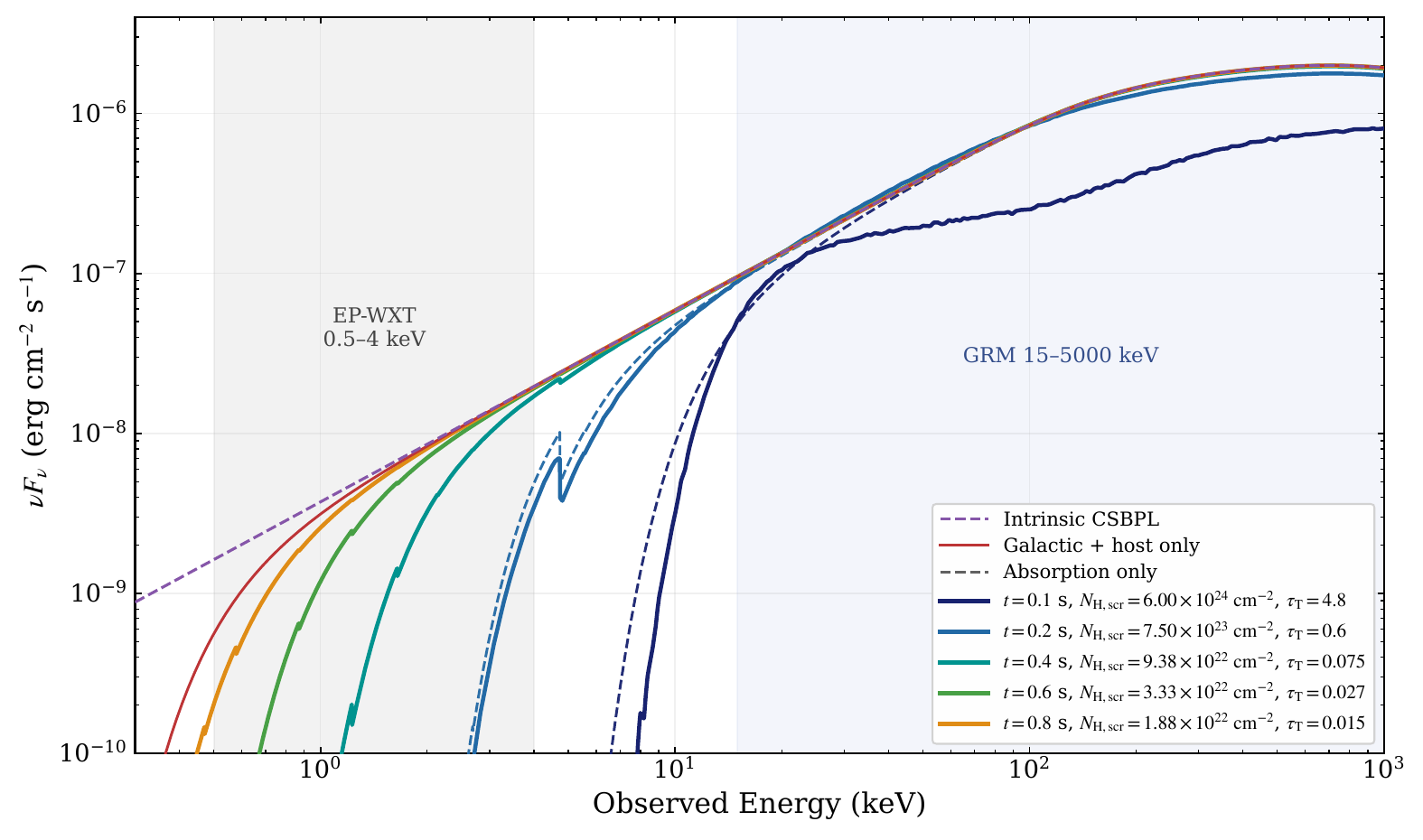}
    \caption{Spectral evolution due to photoelectric
    absorption and cold-electron Compton scattering.
    The purple dashed curve shows the intrinsic CSBPL
    spectrum, held fixed at all epochs. The red curve
    includes only Galactic and host-galaxy absorption.
    Colored solid curves show joint transfer at $t=0.1$,
    $0.2$, $0.4$, $0.6$, and $0.8$~s, with the reference
    screen columns and radial Thomson depths indicated
    in the legend. Colored dashed curves show
    photoelectric-only spectra at $t=0.1$ and $0.2$~s
    for the same screen parameters. Shading indicates
    the EP-WXT (0.5--4~keV) and GRM (15--5000~keV) bands
    within the plotted 0.3--1000~keV range.}
    \label{fig:spectra_all_times}
\end{figure*}

\subsection{Joint photoelectric absorption and Compton scattering}
\label{subsec:joint_transfer}

At sufficiently high column densities, the same screen can
absorb soft X-rays photoelectrically and Compton scatter
higher-energy photons. In the cold-electron limit, recoil
causes scattered photons to lose energy. These photons may
escape at lower energies or undergo further scattering and
photoelectric absorption before escaping.

For the illustrative composition, we adopt an electron
column $N_{\rm e}(t)=1.2N_{\rm H,scr}(t)$ along the line of
sight. The corresponding Thomson optical depth is
\begin{equation}
\tau_{\rm T}(t)=N_{\rm e}(t)\sigma_{\rm T},
\label{eq:illustrative_thomson_depth}
\end{equation}
where $\sigma_{\rm T}$ is the Thomson cross section. For an
incident photon of observed energy $E$, the scattering
optical depth is
\begin{equation}
\tau_{\rm KN}(E,t)=N_{\rm e}(t)
\sigma_{\rm KN}[(1+z)E],
\label{eq:KN_optical_depth}
\end{equation}
where $\sigma_{\rm KN}$ is the total Klein--Nishina cross
section per electron \citep{1929ZPhy...52..853K}. The
prescribed opacity reduction modifies only the
photoelectric term; at fixed $N_{\rm H,scr}$, it does not
change the electron column $N_{\rm e}$.

Let $[\nu F_{\nu,i}]_{\rm PE}$ denote the spectrum with
photoelectric absorption alone, as given by
Equation~(\ref{eq:final_spectrum}). The probability that a
photon traverses the screen along its original path without
scattering is $e^{-\tau_{\rm KN}(E,t)}$. The corresponding
loss from the direct beam is
\begin{equation}
\begin{aligned}
\left[\nu F_{\nu,i}\right]_{\rm loss}
={}&C_{\rm keV}E^2N_i(E)\mathcal{A}(E,t)\\
&\times\left[1-e^{-\tau_{\rm KN}(E,t)}\right].
\end{aligned}
\label{eq:scattering_loss}
\end{equation}

Photons scattered into the energy interval of interest
provide a gain term,
\begin{equation}
[\nu F_{\nu,i}]_{\rm gain}
=C_{\rm keV}E^2N_{i,\rm sc}^{\rm obs}(E,t),
\label{eq:scattering_gain}
\end{equation}
where $N_{i,\rm sc}^{\rm obs}(E,t)$ is the contribution to
the observed photon spectrum from photons that have
undergone at least one scattering. We compute this component
using Monte Carlo transport, updating the photon energy,
direction, and interaction probabilities after each
scattering. Only photons that escape the screen are retained,
and Galactic and host-galaxy absorption is applied at their
final energies. Thus, $N_{i,\rm sc}^{\rm obs}$ includes
photoelectric attenuation along the scattered paths as well
as the fixed foreground absorption.

Combining the loss and gain terms gives the observed
spectral energy distribution:
\begin{equation}
\begin{aligned}
&[\nu F_{\nu,i}(E,t)]_{\rm obs}\\
&\quad=[\nu F_{\nu,i}]_{\rm PE}
      -[\nu F_{\nu,i}]_{\rm loss}
      +[\nu F_{\nu,i}]_{\rm gain}\\
&\quad=[\nu F_{\nu,i}]_{\rm PE}\,
       e^{-\tau_{\rm KN}(E,t)}
       +[\nu F_{\nu,i}]_{\rm gain}\\
&\quad=C_{\rm keV}E^2\Big[
       N_i(E)\mathcal{A}(E,t)e^{-\tau_{\rm KN}(E,t)}\\
&\qquad\qquad\quad +N_{i,\rm sc}^{\rm obs}(E,t)\Big].
\end{aligned}
\label{eq:joint_sed}
\end{equation}
The two terms in brackets represent unscattered photons
remaining in the direct beam and photons that escape after
scattering, respectively. Setting $\tau_{\rm KN}=0$ and
$N_{i,\rm sc}^{\rm obs}=0$ recovers the photoelectric-only
spectrum in Equation~(\ref{eq:final_spectrum}).
Appendix~\ref{app:scattering} extends the calculation to
finite electron temperatures.

To isolate the spectral effects of the evolving screen, we
hold the intrinsic CSBPL shape and normalization fixed at
all epochs. We adopt $E_{\rm b}=150$~keV, $\alpha_1=-0.8$,
$\alpha_2=-1.5$, and $E_{\rm p}=700$~keV, and normalize the
spectrum so that its unabsorbed $\nu F_\nu$ peak is
$2.0\times10^{-6}$~erg~cm$^{-2}$~s$^{-1}$.

Figure~\ref{fig:spectra_all_times} shows the resulting
spectral evolution. At $t=0.1$~s
($\tau_{\rm T}\simeq4.8$), photoelectric absorption
strongly suppresses the soft X-rays, while scattering
further reduces the high-energy flux. At $t=0.2$~s
($\tau_{\rm T}\simeq0.60$), the gain from photons scattered
to lower energies can exceed the direct-beam loss over a
limited energy range. By $t=0.8$~s
($\tau_{\rm T}\simeq0.015$), the spectrum approaches that
expected with Galactic and host-galaxy absorption alone.
Each epoch is calculated independently; scattering delays,
electron heating, and secondary emission are not included.

\section{Application of the Evolving Foreground Screen to GRB~250704B}

\label{sec:application}

In this seciton, we apply the evolving photoelectric screen to the published
pulse spectra to assess whether declining foreground opacity
can explain why EP-WXT detected Pulse~2 but not Pulse~1 in
soft X-rays. We evaluate the attenuation at representative
epochs and compare the resulting band-averaged fluxes with
the EP-WXT upper limits. These calculations illustrate the
pulse contrast but are not exposure-integrated spectral fits.
Appendix~\ref{app:scattering} examines the physical
requirements for the foreground screen and tests Compton
scattering, both alone and jointly with photoelectric
absorption.

\subsection{Adopted spectral and absorption parameters}
We measure $t_{\rm obs}$ from the SVOM/GRM trigger at
08:16:27.100~UTC on 2025 July~4
\citep{2026arXiv260114137L}. We define the shifted time
coordinate $t=t_{\rm obs}+0.10$~s, so that $t=0$ coincides
with the start of the Pulse~1 spectral interval and
$t_0=0.1$~s coincides with the trigger. Neither time origin
should be interpreted as the time of the merger or the onset
of expansion.

Following \citet{2026arXiv260114137L}, we adopt the
Galactic and host-galaxy column densities and redshift
\begin{equation}
\begin{aligned}
N_{\rm H,gal}
&=8.94\times10^{20}~{\rm cm}^{-2},\\
N_{\rm H,host}
&=6.52\times10^{21}~{\rm cm}^{-2},\\
z&=0.661.
\end{aligned}
\label{eq:foreground_columns}
\end{equation}
The host-galaxy column was inferred from the early EP-FXT
spectrum. The published fits used \texttt{tbabs} for the
Galactic component and \texttt{ztbabs} for the host-galaxy
component \citep{2000ApJ...542..914W,2026arXiv260114137L}.
For the diagnostic spectra presented here, we approximate
their combined transmission using
Equation~(\ref{eq:smooth_foreground}), which gives
$\exp[-0.2637(E/1~{\rm keV})^{-2.6}]$ for both pulses.
The Morrison--McCammon cross section is applied only to the
additional screen. At $z=0.661$, its high-energy extension
begins at 6.02~keV in the observer frame. This numerical
boundary is unrelated to the trial SSA break examined in
Section~\ref{sec:ssa}.

We adopt the CSBPL fits reported in Table~S1 of
\citet{2026arXiv260114137L}. For Pulse~1, the SVOM/GRM and
Insight-HXMT fit over $t_{\rm obs}=-0.10$ to $0.10$~s gives
$E_{{\rm b},1}=77.62$~keV,
$E_{{\rm p},1}=272.27$~keV,
$\alpha_{1,1}=-1.08$, $\alpha_{2,1}=-1.79$, and
$\log_{10}K_1=1.28$. For Pulse~2, we use the joint EP-WXT,
SVOM/GRM, and Insight-HXMT fit over
$t_{\rm obs}=0.10$--$0.70$~s, which gives
$E_{{\rm b},2}=100.93$~keV,
$E_{{\rm p},2}=748.17$~keV,
$\alpha_{1,2}=-0.93$, $\alpha_{2,2}=-1.52$, and
$\log_{10}K_2=0.88$. The shorter interval
$t_{\rm obs}=0.10$--$0.40$~s corresponds to the separate
gamma-ray-only fit for Pulse~2.

In Equation~(\ref{eq:csbpl}), $K_i$ corresponds to the
coefficient $A$ of \citet{2026arXiv260114137L}. We hold both
the spectral shapes and normalizations fixed. With $n=5.38$
and $E_{{\rm c},i}=E_{{\rm p},i}/(2+\alpha_{2,i})$, the
cutoff energies are 1296.52 and 1558.69~keV for Pulses~1
and 2, respectively. The maxima of the full $\nu F_\nu$
spectra occur at 279.15 and 749.75~keV, and the
corresponding unabsorbed peak fluxes are
$1.76\times10^{-6}$ and
$2.74\times10^{-6}$~erg~cm$^{-2}$~s$^{-1}$. The red shaded
bands in Figures~\ref{fig:pulse1_spectrum} and
\ref{fig:pulse2_spectrum} reflect the published $1\sigma$
uncertainties in the photon indices.

We explored several combinations of the column and opacity
parameters and selected the values in
Equations~(\ref{eq:application_NH_parameters}) and
(\ref{eq:application_ion_parameters}) to illustrate the
contrast between the pulses. Each opacity correction is
associated with one pulse. We place $t_{\rm break}=0.5$~s
($t_{\rm obs}=0.4$~s) at the end of the gamma-ray-only
interval of Pulse~2, but this transition is not independently
constrained by the data. Varying $N_{\rm H,0}$ from
$5\times10^{24}$ to $7\times10^{24}$~cm$^{-2}$ gives
$N_{\rm H,break}=(4.0\text{--}5.6)\times10^{22}$~cm$^{-2}$.
This scan is illustrative and does not define a statistical
confidence interval.

We evaluate the photoelectrically attenuated spectra
using Equation~(\ref{eq:final_spectrum}) at the ends
of the two spectral intervals,
$t_{{\rm rep},1}=0.2$~s and $t_{{\rm rep},2}=0.8$~s.
The latter epoch ($t_{\rm obs}=0.7$~s) also marks
the end of X-ray Episode~I. These representative
epochs differ from the onset times $t_{{\rm on},i}$
of the opacity corrections. Although the spectral
fits cover the full intervals, each calculation
samples the screen transmission at a single epoch.
The model also leaves the column unspecified during
the first half of the Pulse~1 interval ($0\leq t<t_0$).
Consequently, weak gamma-ray attenuation at the two
selected epochs cannot establish transparency
throughout either exposure.

\subsection{Absorbed spectra and effective column densities}

Between $t=0.2$ and $0.8$~s, the reference column decreases
by a factor of 40, while $f_{\rm ion,total}$ increases from
0.10 to 0.88 (Table~\ref{tab:model_comparison}).
Equation~(\ref{eq:NH_eff}) then gives
\begin{equation}
\frac{N_{\rm H,eff}(0.2~{\rm s})}
     {N_{\rm H,eff}(0.8~{\rm s})}=300.
\label{eq:NHeff_reduction}
\end{equation}
If each opacity correction instead stops growing at the end
of its respective gamma-ray interval ($t=0.2$ and $0.5$~s),
the effective column decreases by a factor of 50. This
difference illustrates the sensitivity of the column
reduction to the assumed duration of opacity growth.

\begin{figure*}[!t]
\centering
\manuscriptfigure{0.86\textwidth}{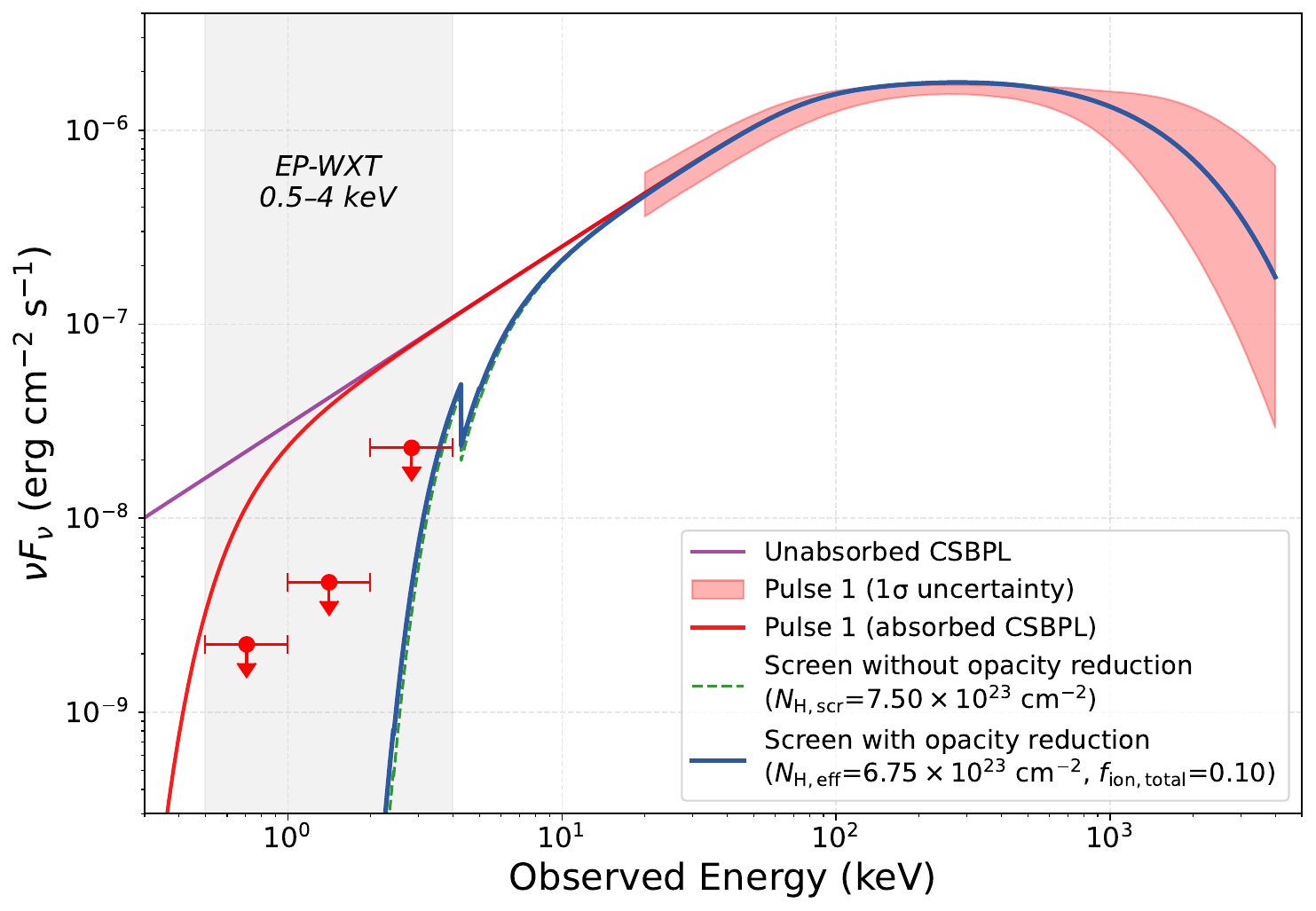}
\caption{
Pulse~1 spectrum with the screen evaluated at $t=0.2$~s
($t_{\rm obs}=0.1$~s). The purple curve shows the intrinsic
CSBPL spectrum. The red curve includes Galactic and
host-galaxy absorption. The shaded envelope reflects
uncertainties in the photon indices \citep{2026arXiv260114137L}.
The green dashed curve adds the foreground screen with
$N_{\rm H,scr}=7.50\times10^{23}$~cm$^{-2}$. The blue
curve also includes the opacity reduction
($f_{\rm ion,total}=0.10$), giving
$N_{\rm H,eff}=6.75\times10^{23}$~cm$^{-2}$.
The gray band marks the EP-WXT energy range. Red arrows
show the Pulse~1 upper limits digitized from Figure~S2 of
\citet{2026arXiv260114137L}. They apply to the full
Pulse~1 interval. Horizontal bars span the 0.5--1, 1--2,
and 2--4~keV bins.}
\label{fig:pulse1_spectrum}
\end{figure*}

For comparison with the EP-WXT limits, we divide the
integrated energy flux in each band by
$\ln(E_{\rm hi}/E_{\rm lo})$, obtaining the mean $\nu F_\nu$
per logarithmic energy interval. With Galactic and
host-galaxy absorption alone, the Pulse~1 extrapolation
exceeds all three limits
(Figure~\ref{fig:pulse1_spectrum}). At $t=0.2$~s, the
additional screen suppresses the predicted band averages
below all three limits, even with only a 10\% opacity
reduction. The largest model-to-limit ratio is 0.42 in the
2--4~keV band.

\begin{figure*}[!t]
\centering
\manuscriptfigure{0.86\textwidth}{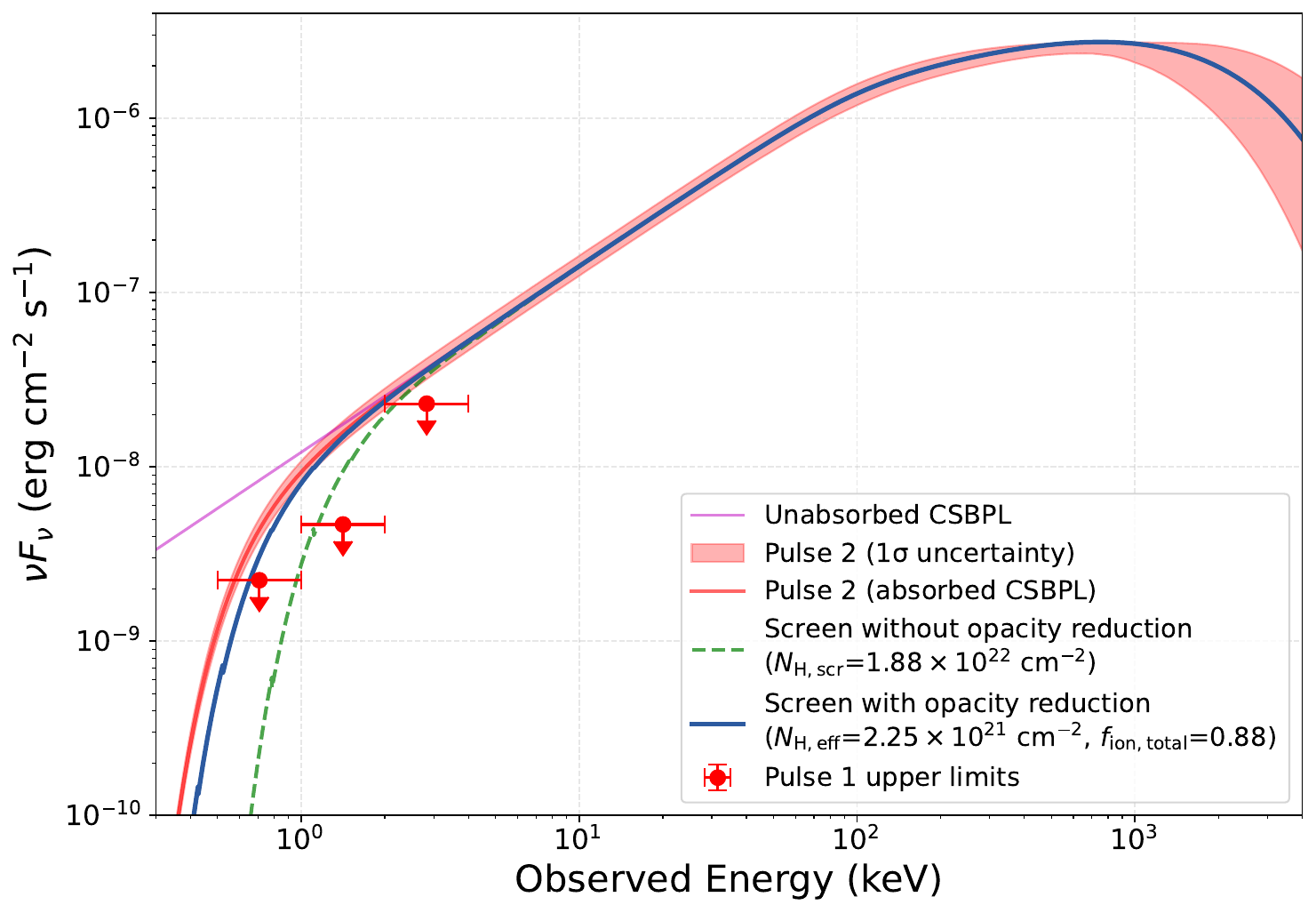}
\caption{
Pulse~2 spectrum with the screen evaluated at $t=0.8$~s
($t_{\rm obs}=0.7$~s), the end of X-ray Episode~I.
The purple and red curves and the red shading follow the
conventions of Figure~\ref{fig:pulse1_spectrum}, here
using the joint X-ray and gamma-ray fit for Pulse~2
\citep{2026arXiv260114137L}. The green dashed curve
includes the screen with $N_{\rm H,scr}=1.88\times10^{22}$~cm$^{-2}$.
The blue curve includes the opacity reduction
($f_{\rm ion,total}=0.88$), giving
$N_{\rm H,eff}=2.25\times10^{21}$~cm$^{-2}$.
The red arrows repeat the \emph{Pulse~1} upper limits
for comparison. EP-WXT detected Pulse~2.}
\label{fig:pulse2_spectrum}
\end{figure*}

At $t=0.8$~s, the Pulse~2 flux in the 0.5--4~keV band is
77\% of the value predicted with Galactic and host-galaxy
absorption alone, even without the opacity correction.
Including the correction raises this fraction to 96\%
(Figure~\ref{fig:pulse2_spectrum}). The decline in the
reference column therefore accounts for much of the recovery
in soft X-ray transmission, with the opacity reduction
providing an additional increase.

Together, these single-epoch calculations show that the
evolving-screen model can successfully explain both the soft
X-ray nondetection of Pulse~1 and the detection of Pulse~2
at a phenomenological level, although the physical origin of
the absorbing material remains unknown.

\begin{table*}[!t]
\centering
\caption{Foreground-screen properties calculated at $t=0.2$~s
for Pulse~1 and $t=0.8$~s for Pulse~2, together with the
soft X-ray detection status reported by
\citet{2026arXiv260114137L}.}
\label{tab:model_comparison}
\begin{tabular}{lcc}
\hline
Quantity & Pulse~1 ($t=0.2$~s) & Pulse~2 ($t=0.8$~s) \\
\hline
$N_{\rm H,scr}$ (${\rm cm}^{-2}$)
& $(7.50\pm1.25)\times10^{23}$
& $(1.88\pm0.31)\times10^{22}$ \\
$f_{\rm ion,total}$
& $0.10$ & $0.88$ \\
$N_{\rm H,eff}$ (${\rm cm}^{-2}$)
& $(6.75\pm1.13)\times10^{23}$
& $(2.25\pm0.38)\times10^{21}$ \\
Reference mass column (g~cm$^{-2}$)
& $1.76$ & $0.0439$ \\
Reference Thomson optical depth
& $0.60$ & $0.015$ \\
EP-WXT result for the full interval
& Nondetection & Detection \\
\hline
\end{tabular}

\par\smallskip
\begin{minipage}{0.95\textwidth}
\footnotesize
Note.---The ranges at both times result from varying only
$N_{\rm H,0}$ over $(5\text{--}7)\times10^{24}$~cm$^{-2}$.
They are correlated and are not statistical errors.
The mass column and Thomson depth use $N_{\rm H,scr}$,
with $\mu_{\rm H}=1.4$ and 1.2 electrons per hydrogen nucleus
(Appendix~\ref{app:scattering}).
\end{minipage}
\end{table*}

\section{Synchrotron self-absorption}
\label{sec:ssa}

Synchrotron self-absorption (SSA) offers an intrinsic
alternative to foreground attenuation: synchrotron photons
can be reabsorbed by the emitting electron population,
suppressing the spectrum below the self-absorption frequency
$\nu_a$. For Pulse~1, \citet{2026arXiv260114137L} estimated
that $h\nu_a\gtrsim6$~keV would be required to satisfy the
EP-WXT limits if $F_\nu\propto\nu^2$ below the break, but
this requirement can differ for other low-energy spectral
shapes. A viable SSA explanation must also place the
emitting region outside the baryonic photosphere and, in the
assumed internal-shock scenario, at or beyond the collision
radius. We therefore first calculate the emission radii
required for a 6~keV break for direct synchrotron and
synchrotron self-Compton emission and test them against
these radius constraints. We then compare the predicted soft
X-ray fluxes of illustrative absorbed spectra with the
EP-WXT limits, since an allowed emission radius alone does
not establish sufficient soft X-ray suppression.

\subsection{Emission radius required for an SSA break in a magnetized outflow}

We calculate the emission radius $R_{\rm SSA}$ required for
an observer-frame 6~keV break using Equations~(6) and (7) of
\citet{2009MNRAS.398.1936S} for direct synchrotron (SYNC)
and synchrotron self-Compton (SSC) emission, respectively.
We denote the frequency and flux density at the $\nu F_\nu$
peak by $\nu_p$ and $f_{\nu_p}$, respectively, and the
characteristic frequency associated with the minimum
electron energy by $\nu_m$. The optically thin power-law
index of $F_\nu$ between $\max(\nu_m,\nu_a)$ and the
high-energy cutoff is denoted by $\beta_1$.

We consider two frequency orderings:
$\nu_a<\nu_m<\nu_p$ (AMP) and $\nu_m<\nu_a<\nu_p$ (MAP).
For SYNC, these correspond to Cases~III and I, respectively,
of \citet{2009MNRAS.398.1936S}. For SSC, $\nu_a$ and $\nu_m$
denote the upscattered frequencies corresponding to the
absorption and characteristic breaks of the seed spectrum.
This estimate assumes that direct synchrotron emission
contributes negligibly from soft X-rays to gamma rays
\citep{2009MNRAS.398.1936S}.

\begin{table*}[t]
\centering
\caption{Adopted spectral inputs for the SSA radius calculation.}
\label{tab:ssa_spectral_inputs}
\begin{tabular}{lcc}
\hline
Quantity & AMP & MAP \\
\hline
$f_{\nu_p}$ (mJy) & 2.43 & 2.50 \\
$\nu_p$ (Hz) & $7.68\times10^{19}$ & $8.16\times10^{19}$ \\
$\nu_m$ (Hz) & $1.32\times10^{19}$ & --- \\
$\beta_1$ & $-0.62$ & $-0.27$ \\
\hline
\end{tabular}
\par\smallskip
\begin{minipage}{0.88\textwidth}
\footnotesize
Note.---AMP denotes $\nu_a<\nu_m<\nu_p$ and MAP denotes
$\nu_m<\nu_a<\nu_p$. Frequencies and flux densities are in the
observer frame. The dash indicates that $\nu_m$ is not
explicitly required for the MAP radius calculation.
\end{minipage}
\end{table*}

Table~\ref{tab:ssa_spectral_inputs} lists the two sets of
Pulse~1 spectral inputs. For AMP, our separate calculation
gives $\beta_1=-0.62$ and $h\nu_m\simeq54.6$~keV. For MAP,
the cutoff power-law (CPL) photon index $\alpha=-1.27$
reported by \citet[Table~S1]{2026arXiv260114137L} gives
$\beta_1=\alpha+1=-0.27$. The MAP radius calculation
requires $\nu_m<\nu_a$ but does not constrain $\nu_m$
relative to the EP-WXT band. In neither case do we identify
$\nu_m$ with the empirical CSBPL break used in
Section~\ref{sec:application}.

We define the dimensionless quantities
$f=f_{\nu_p}/(1~{\rm mJy})$,
$u=\nu_p/(10^{19}~{\rm Hz})$, and
$v=\nu_m/(10^{17}~{\rm Hz})$ for the spectral inputs, with
$b=B'/(10^5~{\rm G})$ and $r=R/(10^{14}~{\rm cm})$ for the
magnetic field and radius, respectively. The
redshift-dependent factors are
$g=\Gamma/[300(1+z)]$ and
$d=D_L/[10^{28}~{\rm cm}\,(1+z)]$. We further define
$P_1=(C_1/2)f\,u^{-\beta_1}v^{\beta_1}d^2r^{-2}$ and
$P_2=(C_2/2)f\,u^{-\beta_1}d^2r^{-2}$.

For direct synchrotron emission, when $\nu_a<\nu_m$,
\begin{equation}
 \frac{\nu_a}{\mathrm{Hz}}=
 10^{14.6-6\beta_1/5}P_1^{3/5}
 v^{-1/2}g^{9/10}b^{3/10},
 \label{eq:ssa_sync_upper}
\end{equation}
and when $\nu_m<\nu_a<\nu_p$,
\begin{equation}
 \frac{\nu_a}{\mathrm{Hz}}=
 \left(10^{38.5-19\beta_1}P_2g^{3/2}b^{1/2}\right)^{1/(2.5-\beta_1)}.
 \label{eq:ssa_sync_lower}
\end{equation}
The corresponding approximate relations for SSC are
\begin{equation}
 \frac{\nu_a}{\mathrm{Hz}}=
 10^{15-6\beta_1/5}P_1^{3/5}
 v^{-7/20}g^{3/4}b^{3/20}
 \label{eq:ssa_ssc_upper}
\end{equation}
for $\nu_a<\nu_m$, and
\begin{equation}
 \frac{\nu_a}{\mathrm{Hz}}=
 \left(10^{35-19\beta_1}P_2g^{5/4}b^{1/4}\right)^{1/(2.25-\beta_1)}
 \label{eq:ssa_ssc_lower}
\end{equation}
for $\nu_m<\nu_a<\nu_p$. We approximate the index-dependent
coefficients in Appendix~A of \citet{2009MNRAS.398.1936S}
by $C_1=C_2=2$ and solve these relations for
$R=R_{\rm SSA}$ at $h\nu_a=6$~keV. At the redshift in
Equation~(\ref{eq:foreground_columns}), we use
$D_L\simeq1.26\times10^{28}$~cm, calculated with the
Planck18 cosmology in Astropy
\citep{2020A&A...641A...6P,2022ApJ...935..167A}. The SSC
relation provides a characteristic-frequency estimate rather
than a calculation of the Compton redistribution of
self-absorbed seed photons. We therefore treat the resulting
SSC value of $R_{\rm SSA}$ as a nominal radius constraint.

We adopt the comoving magnetic-field prescription of
\citet{2002ApJ...581.1236Z}:
\begin{equation}
 B'(R,\Gamma)=10^6~{\rm G}\,
 \epsilon_{x1}L_{52}^{1/2}R_{13}^{-1}\Gamma_2^{-1},
 \label{eq:ssa_wind_field}
\end{equation}
where $L_{52}=L/(10^{52}~{\rm erg~s^{-1}})$,
$R_{13}=R/(10^{13}~{\rm cm})$, and $\Gamma_2=\Gamma/100$.
The normalization is
\[
 \epsilon_{x1}=0.82\left(\frac{\sigma}{1+\sigma}\right)^{1/2}
 +1.4(\zeta_1\epsilon_{B,-1}\theta_p)^{1/2}.
\]
Here $\sigma$ is the ratio of magnetic to kinetic
luminosity. The two terms represent the field carried by the
outflow and the assumed shock-generated field, respectively.
We use the isotropic-equivalent peak luminosity of
GRB~250704B, $L_\gamma=1.8\times10^{52}$~erg~s$^{-1}$
\citep[Table~1]{2026arXiv260114137L}, as a luminosity scale
and assume a wind luminosity
$L=L_{\rm w}=2L_\gamma=3.6\times10^{52}$~erg~s$^{-1}$.
We adopt $\sigma=50$, compression ratio $\zeta=10$
($\zeta_1=\zeta/10$), magnetic energy fraction
$\epsilon_B=0.1$ ($\epsilon_{B,-1}=\epsilon_B/0.1$), and
dimensionless post-shock proton thermal energy $\theta_p=1$.
Substituting this magnetic-field prescription into the SSA
relations gives $R_{\rm SSA}\propto\Gamma^{2/5}$ for SYNC
and $R_{\rm SSA}\propto\Gamma^{4/9}$ for SSC at fixed break
energy and wind parameters.

\begin{figure*}[t!]
\centering
\includegraphics[width=0.81\textwidth]{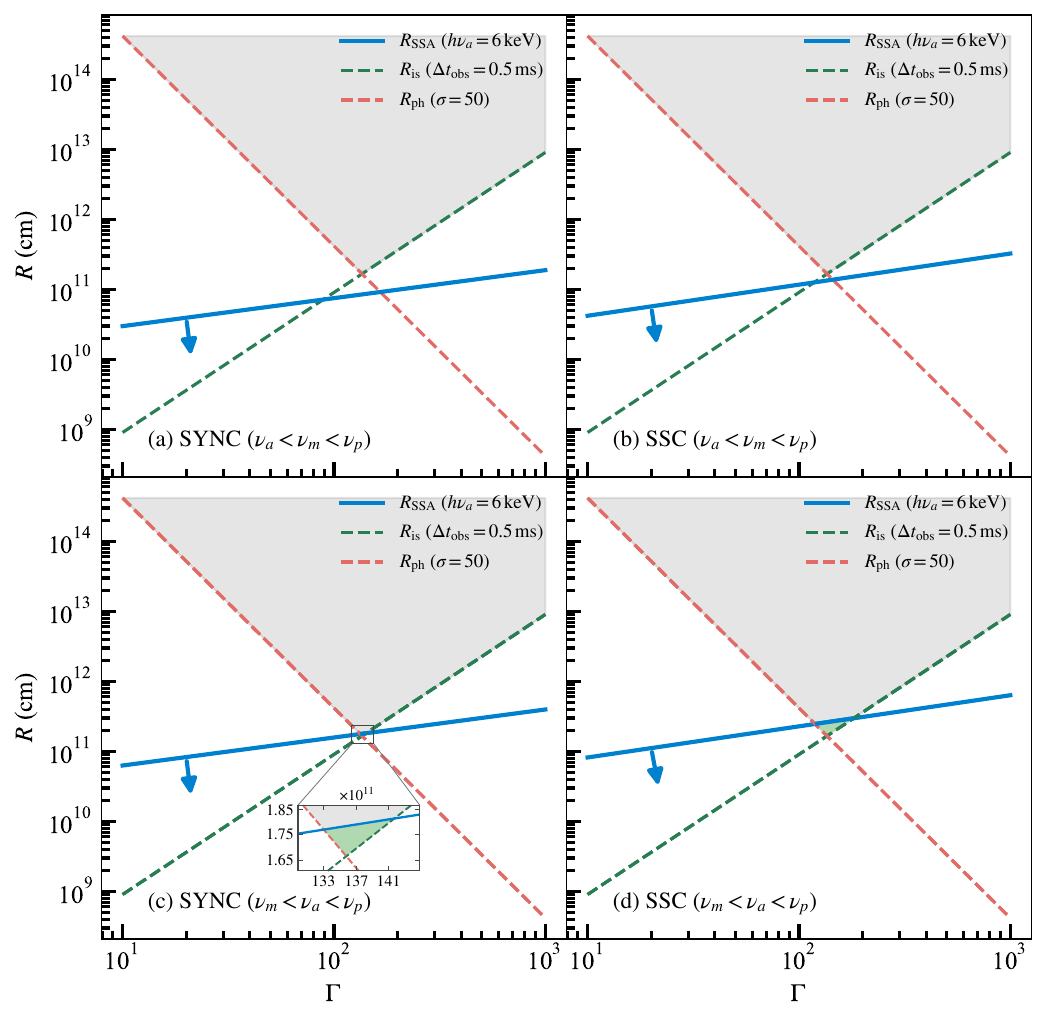}
\caption{Emission radius $R$ versus bulk Lorentz factor $\Gamma$.
The blue curves give $R_{\rm SSA}$ for $h\nu_a=6$~keV
from Equations~(\ref{eq:ssa_sync_upper})--(\ref{eq:ssa_ssc_lower})
with the field in Equation~(\ref{eq:ssa_wind_field}).
The dashed green and orange curves show $R_{\rm is}$
($\Delta t_{\rm obs}=0.5$~ms) and $R_{\rm ph}$ ($\sigma=50$),
respectively. The gray and light green areas together
satisfy $R\geq\max(R_{\rm is},R_{\rm ph})$.
For $h\nu_a=6$~keV, solutions exist only for
$\Gamma\simeq133$--142 in (c) and
$\Gamma\simeq119$--181 in (d). The inset in panel (c)
magnifies the light green region outlined by the box.
If 6~keV is instead a lower
limit, the arrows point toward smaller radii and higher
break energies. The light green areas then give the
additional allowed radii, subject to the assumed spectral
ordering. Panels (a) and (b) use the AMP inputs, and
(c) and (d) use the MAP inputs of
Table~\ref{tab:ssa_spectral_inputs}. The left and right
columns show SYNC and SSC, respectively.}
\label{fig:ssa_outflow}
\end{figure*}

\subsection{Photospheric and internal-shock radius constraints}

For a coasting wind with one electron per proton and
negligible pair loading, we adopt the radial Thomson
optical-depth prescription
\citep[e.g.,][]{2015PhR...561....1K} with kinetic luminosity
$L_{\rm w}/(1+\sigma)$. The resulting baryonic photospheric
radius is
\begin{equation}
 R_{\rm ph}\simeq5.9\times10^{12}
 \frac{L_{\rm w,52}}{(1+\sigma)\Gamma_2^3}~{\rm cm},
 \label{eq:ssa_wind_photosphere}
\end{equation}
where $L_{\rm w,52}$ is the total wind luminosity in units
of $10^{52}~{\rm erg~s^{-1}}$. Following
\citet{2002ApJ...581.1236Z}, we estimate the characteristic
internal-shock radius as
\begin{equation}
 R_{\rm is}\simeq\frac{c\Gamma^2\Delta t_{\rm obs}}{1+z},
 \label{eq:ssa_wind_variability}
\end{equation}
where $\Delta t_{\rm obs}=0.5$~ms is an assumed
observer-frame shell-separation timescale. This is distinct
from the minimum gamma-ray variability timescale measured
for the full burst, which is about 5~ms
\citep{2026arXiv260114137L}. We set the coefficient in the
expression for $R_{\rm is}$ to unity, although its precise
value depends on the Lorentz-factor contrast between shells.
We assume that emission occurs at or beyond the collision
radius, so $R_{\rm is}$ serves as a lower bound on the
emission radius in this comparison. A constraint based on
angular arrival-time smearing would instead impose an upper
bound on $R$.

For an exact 6~keV break, a viable solution must satisfy
$R_{\rm SSA}\geq\max[R_{\rm ph},R_{\rm is}]$ at the same
$\Gamma$. These solutions correspond to the portions of the
blue curves in Figure~\ref{fig:ssa_outflow} that lie above
both radius limits. We quantify the overlap using
\begin{equation}
\mathcal{Q}=
\max_{10\leq\Gamma\leq1000}
\frac{R_{\rm SSA}(\Gamma)}
{\max[R_{\rm ph}(\Gamma),R_{\rm is}(\Gamma)]}.
\label{eq:ssa_overlap_criterion}
\end{equation}
An allowed radius exists when $\mathcal{Q}\geq1$. For
panels (a)--(d) of Figure~\ref{fig:ssa_outflow}, we obtain
$\mathcal{Q}\simeq0.51$, 0.80, 1.07, and 1.56,
respectively. Thus, only the MAP cases admit an exact
6~keV break within the adopted radius constraints. Over the
allowed Lorentz-factor intervals in
Figure~\ref{fig:ssa_outflow},
$R_{\rm SSA}\simeq(1.76\text{--}1.81)\times10^{11}$~cm
for SYNC and $(2.45\text{--}2.95)\times10^{11}$~cm for SSC.

The existence and extent of the overlap depend on the
assumed outflow parameters. At $\sigma=50$, increasing
$\Delta t_{\rm obs}$ to 2 or 5~ms removes the overlap in all
four panels; for panel (d), $\mathcal{Q}$ decreases to
approximately 0.60 or 0.32, respectively. At 2~ms,
increasing $\sigma$ to 80 still leaves no overlap, with
$\mathcal{Q}\simeq0.69$ for panel (d). Thus, neither 2~ms
example permits a 6~keV break. More generally, shorter
shell-separation times reduce $R_{\rm is}$, whereas higher
magnetization reduces $R_{\rm ph}$ and can enlarge the
allowed region. Retaining only the wind-carried field at
$\sigma=50$ and 0.5~ms gives $\mathcal{Q}\simeq0.87$ and
1.40 for panels (c) and (d), respectively. Omitting the
shock-generated field therefore removes the SYNC overlap
but preserves the SSC overlap. This distinction is important
because efficient dissipation in internal shocks is
difficult to achieve in a highly magnetized flow
\citep{2011MNRAS.416.2193N}.

\subsection{Illustrative Pulse~1 spectra with a 6~keV SSA break}

\begin{figure*}[t!]
\centering
\includegraphics[width=0.96\textwidth]{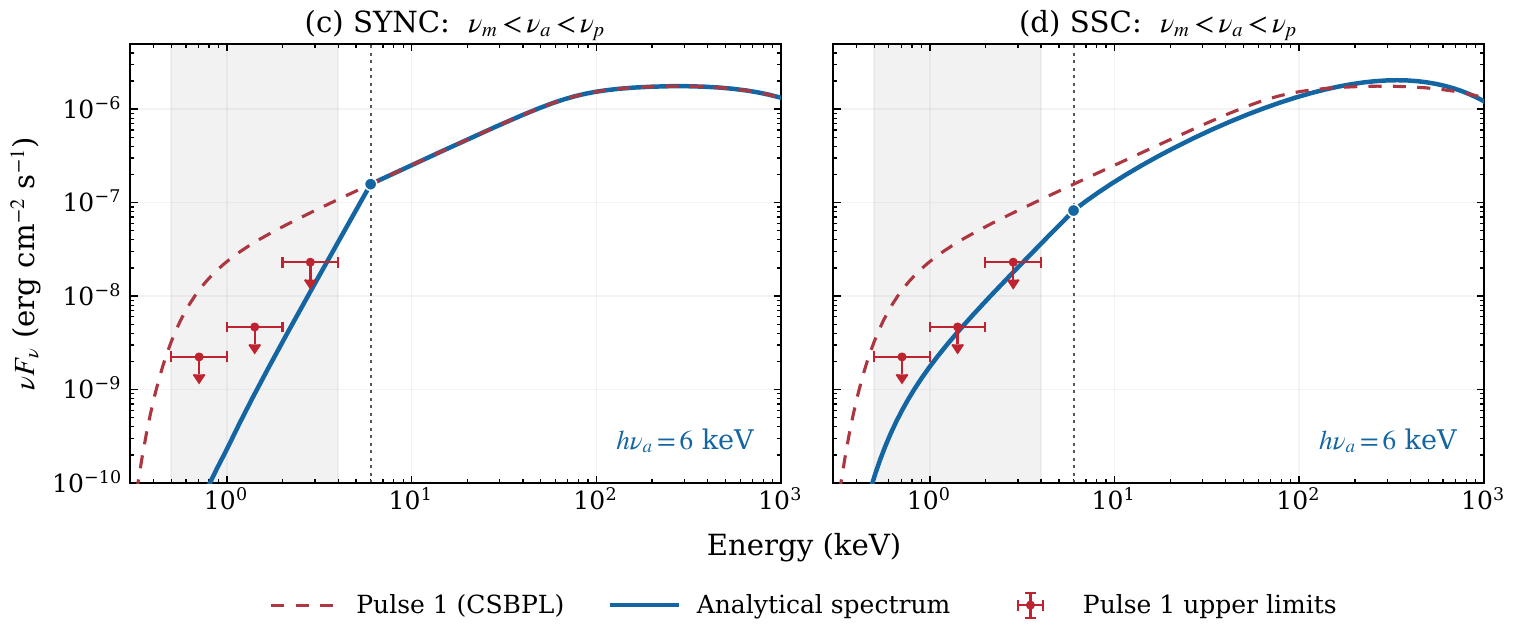}
\caption{Illustrative spectra for cases (c) and (d) of
Figure~\ref{fig:ssa_outflow}. The blue curves show the
synchrotron spectrum (c) and the SSC template with
$\kappa=0.70$ (d). Blue dots and vertical dotted lines
mark 6~keV. The red dashed curve shows the Pulse~1 CSBPL
continuum, which the SYNC model follows above the break. All curves include Galactic and host absorption.
Red arrows denote the EP-WXT upper limits in the three
energy bins within the shaded band.}
\label{fig:ssa_pulse1_spectra}
\end{figure*}

The break energy reaches its maximum at
$R=R_{\rm ph}=R_{\rm is}\simeq1.66\times10^{11}$~cm and
$\Gamma\simeq136$. The maximum break energies in
Figure~\ref{fig:ssa_outflow}(a)--(d) are 2.16, 4.44, 6.37,
and 8.94~keV, respectively, so only cases (c) and (d) reach
6~keV. At this Lorentz factor, obtaining the exact 6~keV
break shown in Figure~\ref{fig:ssa_pulse1_spectra} requires
$R\simeq1.78\times10^{11}$~cm for SYNC and
$2.60\times10^{11}$~cm for SSC. For SYNC, we join the
Pulse~1 CSBPL continuum at 6~keV to
$F_\nu\propto\nu^{5/2}$ down to $h\nu_m=1$~keV, chosen for
illustration, and to $F_\nu\propto\nu^2$ below this
frequency \citep{2009MNRAS.398.1936S}.

For SSC, we combine the MAP inputs in
Table~\ref{tab:ssa_spectral_inputs} with the logarithmic
term for weak self-absorption in the Thomson limit
\citep[Equation~(36)]{2013MNRAS.435.2520G} and a
phenomenological cutoff. For $\nu\geq\nu_a$,
\begin{equation}
 F_\nu=f_{\nu_p}y^{\beta_1}
 \frac{L(\nu)}{L(\nu_p)}
 \exp\!\left[\frac{q}{\kappa}(1-y^\kappa)\right],
 \label{eq:ssa_illustrative_continuum}
\end{equation}
where $y=\nu/\nu_p$, $L(\nu)=C_p+\ln(\nu/\nu_a)$,
$C_p=2(2p+5)/[(p+1)(p+4)]$, and
$p=1-2\beta_1$. Setting
$q=1+\beta_1+1/L(\nu_p)$ ensures that the $\nu F_\nu$ peak
remains at $\nu_p$. Below $\nu_a$, we join an
$F_\nu\propto\nu$ branch continuously to
Equation~(\ref{eq:ssa_illustrative_continuum}). Both spectra
include Galactic and host-galaxy absorption.

The SYNC band-averaged fluxes are 0.034, 0.25, and 0.61
times the EP-WXT upper limits in the 0.5--1, 1--2, and
2--4~keV bands, respectively. For SSC, we scan
$0.2\leq\kappa\leq1.2$. Minimizing the root-mean-square
(RMS) logarithmic deviation from the Pulse~1 CSBPL spectrum
over 10--1000~keV, with equal weight per logarithmic energy
interval, gives $\kappa\simeq0.49$. However, the resulting
1--2~keV flux exceeds the upper limit by 40\%. We therefore
select $\kappa=0.70$ to illustrate a turnover satisfying
all three limits. The corresponding flux-to-limit ratios
are 0.32, 0.96, and 0.85, although the resulting spectrum
lies 26\% below the CSBPL curve at 15~keV.

The SSC result is also sensitive to how the two spectral
branches are joined. Using the relative coefficients of the
asymptotes in \citet[Equation~(36)]{2013MNRAS.435.2520G}
instead of imposing continuity raises the 1--2~keV
flux-to-limit ratio to 1.22. A self-consistent SSC
calculation would require the same electron distribution to
produce both the seed photons and the scattered emission.

\section{Conclusions and Discussion}
\label{sec:conclusions}
\label{sec:discussion}

GRB~250704B exhibited two distinct gamma-ray pulses, but
only Pulse~2 had a detected soft X-ray counterpart. We have
investigated two possible explanations for the soft X-ray
deficit of Pulse~1: evolving foreground absorption and
synchrotron self-absorption (SSA).

If the intrinsic gamma-ray spectrum of Pulse~1 extends into
the soft X-ray band as described by the adopted CSBPL model,
an evolving foreground screen can suppress its soft X-ray
emission. Between $t=0.2$ and $0.8$~s, the adopted reference
column decreases by a factor of 40. Including the prescribed
opacity reduction, the effective column decreases from
$6.75\times10^{23}$ to
$2.25\times10^{21}$~cm$^{-2}$, a factor of 300. The two
single-epoch calculations therefore provide a
phenomenological explanation for both the soft X-ray
nondetection of Pulse~1 and the detection of Pulse~2,
although they do not constitute exposure-integrated spectral
fits. Expansion and increasing ionization may both contribute
to the rapid decline in opacity. However, because they enter
the photoelectric optical depth through the product
$N_{\rm H,scr}(1-f_{\rm ion,total})$, their individual
contributions cannot be distinguished within the present model.

Time-dependent absorption during prompt emission has been
reported previously. During the long GRB~000528,
\citet{2004ApJ...614..301F} found evidence for a declining
column and attributed it to photoionization of the
surrounding gas. This event provides a useful observational
precedent, but the opacity change invoked for GRB~250704B
would have to occur on a much shorter, subsecond timescale.
Moreover, the physical origin of the absorbing material
remains unknown. In particular, it is uncertain whether
sufficient material can remain along the line of sight after
jet breakout to suppress soft X-rays while allowing the
observed gamma rays to escape.

Propagation through scattering material could also contribute
to the differences between the gamma-ray spectra.
Appendix~\ref{app:scattering} examines this possibility using
the Pulse~2 spectrum as the fixed incident template.
Scattering alone reproduces the Pulse~1 template with a
maximum absolute fractional residual of 7.2\% over
10--1000~keV, but overpredicts the MeV tail. Including
photoelectric absorption and imposing the EP-WXT limits gives
a maximum residual of 10.2\% in the same band. However, the
latter solution requires a mean reference column about nine
times that adopted for Pulse~1 in
Section~\ref{sec:application}. It therefore cannot be
identified directly with the screen in that calculation. The
spectral agreement demonstrates the feasibility of these
transfer effects but does not yet provide a unique physical
solution.

SSA remains an intrinsic alternative to foreground
attenuation. For $\sigma=50$ and an assumed shell-separation
time of 0.5~ms, only the ordering $\nu_m<\nu_a<\nu_p$ permits
an exact 6~keV break while satisfying both the photospheric
and internal-shock radius constraints. Increasing the
separation time to 2~ms removes both 6~keV solutions under
the same assumptions. Both illustrative spectra in
Figure~\ref{fig:ssa_pulse1_spectra} satisfy the EP-WXT
limits for Pulse~1, although the SSC prediction lies close
to the 1--2~keV upper limit and is sensitive to the
prescription used to join the spectral branches. A larger
emission radius during Pulse~2 could shift the turnover to
lower energies and allow soft X-rays to escape, but this
possible evolution between the pulses remains to be
demonstrated.

Related spectral and temporal diversity has been observed in
other short GRBs. In GRB~050709, an initial hard spike
lasting approximately 0.2~s was followed by a 0.3~s soft
tail detected only in the 2--10~keV band.
\citet{2024PASJ...76..550O} suggested that this soft
component could originate from thermal emission associated
with a jet-driven cocoon. More recently, GRB~260411A was
associated with the approximately 8~s soft X-ray transient
EP260411a. Its pulse width increases and its peak shifts to
later times toward lower photon energies, while broadband
spectral analysis supports a common origin for the X-ray and
gamma-ray emission \citep{2026arXiv261118210Y}.

For GRB~250704B, the initial X-ray spike coincides with
Pulse~2 and is consistent with its gamma-ray spectrum
\citep{2026arXiv260114137L}. The distinguishing constraint
is therefore the absence of a comparable soft X-ray
counterpart to Pulse~1, rather than the presence of the
spike alone. Foreground absorption and SSA are not mutually
exclusive and could both contribute to this deficit.
Time-resolved broadband spectroscopy could help distinguish
their contributions through the detection of evolving
photoelectric absorption edges or the characteristic
optically thick spectral slope below an SSA break. A
quantitative comparison with the observations will require
integrating the evolving spectra over the spectral
extraction intervals and folding them through the detector
responses.

\begin{acknowledgements}
This work was supported by the National Natural Science Foundation of China (grant Nos. 12573046 and 12121003), the China Manned Space Project (grant No. CMS-CSST-2021-B11), the Fundamental Research Funds for the Central Universities, and the Program for Innovative Talents and Entrepreneurs in Jiangsu.
\end{acknowledgements}

\clearpage

\appendix
\section{Foreground-screen constraints and Compton scattering}
\label{app:scattering}
\restartappendixnumbering
\renewcommand{\theHequation}{\thesection.\arabic{equation}}

\subsection{Screen column and Monte Carlo transport}
\label{subsec:absorber_mass}

For the reference composition, the mass column is
$\Sigma_{\rm scr}=\mu_{\rm H}m_pN_{\rm H,scr}$, where
$\mu_{\rm H}=1.4$ and $m_p$ is the proton mass.
The opacity correction changes $N_{\rm H,eff}$ at fixed mass.
For example, the Pulse~1 reference column in
Table~\ref{tab:model_comparison} gives
$\Sigma_{\rm scr}=1.76$~g~cm$^{-2}$.
A uniform patch of half-opening angle $\theta_{\rm scr}\ll1$
at radius $R_{\rm abs}$ would have mass
$M_{\rm scr}\simeq\pi(\theta_{\rm scr}R_{\rm abs})^2\Sigma_{\rm scr}$,
or $2.8\times10^{-11}M_\odot$ for $\theta_{\rm scr}=0.1$
and $R_{\rm abs}=10^{12}$~cm. The area and composition
of the absorber remain unknown.

The line-of-sight column determines the direct beam, but
the scattered flux also depends on the geometry.
For Figure~\ref{fig:spectra_all_times}, we compute this flux
for an isotropic central source surrounded by a uniform,
stationary shell with inner and outer radii $0.8R$ and $R$.
Spherical symmetry allows us to collect photons escaping
in all directions. This geometry is illustrative.

We sample incident observer-frame energies $E_0$ uniformly
in $\ln E_0$ from 0.1 to 30,000~keV to include photons
that can scatter into the plotted band. Each of the
$N_{\rm pkt}$ packets carries a photon flux
$w=E_0N_i(E_0)\ln(E_{\max}/E_{\min})/N_{\rm pkt}$,
where $E_{\min}$ and $E_{\max}$ are the sampling bounds.
We follow $6.0\times10^6$ packets at $t=0.1$~s,
$3.6\times10^6$ at $0.2$~s, and $1.2\times10^6$ at each
later epoch. Transport starts at energy $(1+z)E_0$ in
the screen frame, with $z=0.5$.

For the scattered component, we force the first interaction
to be a scattering and multiply $w$ by its probability,
\begin{equation}
P_{\rm 1,sc}=\frac{\tau_{\rm KN}}{\tau_{\rm tot}}
            \left(1-e^{-\tau_{\rm tot}}\right),
\qquad \tau_{\rm tot}=\tau_{\rm scr}+\tau_{\rm KN},
\label{eq:first_scatter_probability}
\end{equation}
with both depths evaluated at $(E_0,t)$. The factor
$1-e^{-\tau_{\rm tot}}$ gives the probability of an
interaction before escape, and $\tau_{\rm KN}/\tau_{\rm tot}$
is the conditional probability that it is a scattering.
The loss in Equation~(\ref{eq:scattering_loss}) instead
refers to removal from the photoelectrically attenuated beam.

We draw the first interaction depth from an exponential
distribution truncated at $\tau_{\rm tot}$. At each
scattering we sample the angle $\theta'$ from the
Klein--Nishina differential cross section
\citep{1929ZPhy...52..853K} and update the photon energy
in the electron rest frame according to
\begin{equation}
E'_{\rm out}=\frac{E'_{\rm in}}
 {1+(E'_{\rm in}/m_ec^2)(1-\cos\theta')},
\label{eq:compton_recoil}
\end{equation}
where $m_e$ is the electron mass. Along the new direction
we draw an optical depth $-\ln U$, with $U$ uniform on
$(0,1)$. The photon escapes if this exceeds the optical
depth to the boundary at the new energy. Otherwise, we select
scattering or absorption in proportion to the local
opacities. Absorption terminates the history. We sum the
weights of escaping packets in each observer-frame energy
bin and divide by its width before applying the foreground
transmission as in Section~\ref{subsec:joint_transfer}.
At each epoch we verify that the direct, scattered, and
absorbed photon weights sum to the incident weight.

\subsection{Compton scattering of a common incident spectrum}
\label{subsec:compton_test}

To test whether scattering can account for the lower peak
energy and weaker MeV tail of Pulse~1, we fix the incident
CSBPL shape and normalization to the published Pulse~2 fit
\citep{2026arXiv260114137L} and adopt $z=0.661$.
We vary the electron column independently of
Section~\ref{sec:application} and omit photoelectric
absorption and the EP-WXT constraints in this test.

In this test and in Appendix~\ref{subsec:joint_compton_absorption},
we use the same incident energy sampling and recoil law
as in Appendix~\ref{subsec:absorber_mass}. We now simulate
both direct and scattered photons, following $1.6\times10^6$
packets per region in the final calculations without
renormalizing the escaping spectra.
Electrons follow a Maxwell--J\"uttner distribution in the
local bulk frame. We transform photon energies and directions
to the electron rest frame for each scattering and back to
the source frame afterward. The scattering rate includes
the relative velocity factor
$1-\boldsymbol{\beta}_e\cdot\hat{\boldsymbol n}$, where
$\boldsymbol{\beta}_e$ is the electron velocity in units of
$c$ and $\hat{\boldsymbol n}$ is the photon direction in
the source frame \citep[see, e.g.,][]{2009ApJS..184..387D}.

We test uniform spheres and shells ($R_{\rm in}/R=0$ or
0.8) with radial Thomson depths of 1.5--20,
$kT_e=0$--100~keV, and radial bulk velocities
$\boldsymbol{\beta}_{\rm bulk}=\beta_{\rm s}\boldsymbol r/R$
with $0\leq\beta_{\rm s}\leq0.6$. We also allow a transparent
path. Each independent region $j$ receives a fraction $f_j$
of the incident flux, giving
\begin{equation}
N_{\rm mix}(E)=\sum_j f_j N_{{\rm out},j}(E),
\qquad f_j\geq0,\qquad \sum_j f_j=1,
\label{eq:compton_mixture}
\end{equation}
where $N_{{\rm out},j}$ is the escaping spectrum for the
full Pulse~2 input through region $j$. The weights describe
a partition of the incident flux. They do not measure
the covering fraction of the foreground screen.

We minimize $\max_k|r_k-1|$ by linear programming, where
$r_k$ is the ratio of the model to Pulse~1 photon flux
integrated over bin $k$. We use 44 logarithmic bins
from 10 to 1000~keV. These residuals compare spectral
templates without folding them through a detector response.
As the Klein--Nishina cross section decreases with energy,
we reserve 1000--3000~keV for an independent check.

\begin{figure}[!htbp]
\centering
\includegraphics[width=0.75\textwidth]{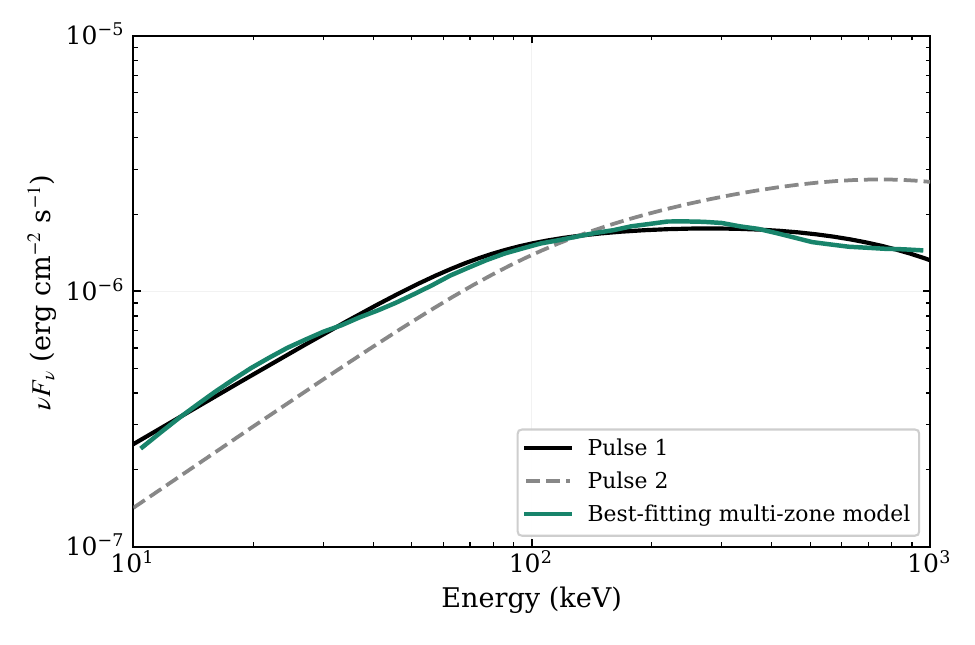}
\caption{Comparison of the published CSBPL spectra of
Pulse~1 (black solid) and Pulse~2 (gray dashed) with the
best-fitting multi-zone Compton scattering model (green
solid). The incident Pulse~2 spectrum and normalization
are fixed. We optimize the weights over 10--1000~keV and omit
photoelectric absorption.}
\label{fig:compton_spectra}
\end{figure}

\begin{figure}[!htbp]
\centering
\includegraphics[width=0.75\textwidth]{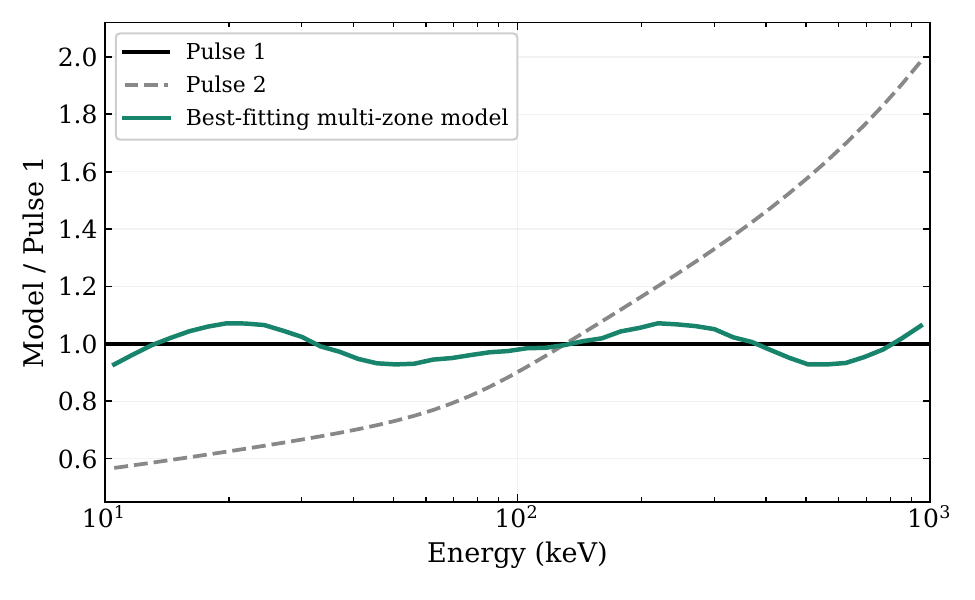}
\caption{Ratios to the published Pulse~1 spectrum over
10--1000~keV. The black line denotes Pulse~1 (unity),
the gray dashed line is Pulse~2, and the green solid
line is the same best-fitting multi-zone scattering model
as in Figure~\ref{fig:compton_spectra}. Ratios are evaluated
from the photon flux integrated in each optimization bin.}
\label{fig:compton_ratio}
\end{figure}

The best model assigns 18.2\% of the incident flux to the
transparent path and the rest to five scattering regions
(Table~\ref{tab:compton_components}). The maximum fractional
deviation is 7.2\% over 10--1000~keV
(Figures~\ref{fig:compton_spectra} and~\ref{fig:compton_ratio}).
The estimated Monte Carlo sampling error is at most 0.6\%
per bin. With the same weights, the predicted photon flux
in the highest bin near 3~MeV is 2.09 times the Pulse~1 value.

\begin{table}[!htbp]
\centering
\caption{Components of the scattering-only model in
Figure~\ref{fig:compton_spectra}.}
\label{tab:compton_components}
\begin{tabular}{ccc}
\hline
$\tau_{{\rm T},j}$ & $kT_{e,j}$ (keV) & $f_j$ \\
\hline
0   & \ldots & 0.18238\\
12  & 3      & 0.15365\\
1.5 & 100    & 0.35613\\
8   & 30     & 0.13181\\
20  & 10     & 0.16220\\
20  & 100    & 0.01384\\
\hline
\end{tabular}
\par\smallskip
\begin{minipage}{0.78\textwidth}
\footnotesize
Note.---The first row represents the transparent path.
All five scattering regions are static, filled spheres
($\beta_{\rm s}=0$ and $R_{\rm in}/R=0$).
The weights sum to unity before rounding.
\end{minipage}
\end{table}

Multiple scattering also broadens the pulse. For a photon
with path length $\ell$, escape position $\boldsymbol r_{\rm esc}$,
and escape direction $\hat{\boldsymbol n}_{\rm esc}$, the
dimensionless delay is
$u=(\ell-\boldsymbol r_{\rm esc}\cdot\hat{\boldsymbol n}_{\rm esc})/R$.
For photons escaping at 10--1000~keV, the photon-weighted
10th and 90th percentiles differ by $\Delta u_{10-90}=8.30$.
For a common radius $R$, the observer-frame width is
$\Delta t_{10-90}=(1+z)R\Delta u_{10-90}/c$.
Requiring $\Delta t_{10-90}\leq0.2$~s gives
$R\lesssim4.35\times10^8$~cm. This bound constrains the
cloud size. The distance from the engine remains unknown.

The Pulse~1 photon flux at 10--1000~keV is
$40.73$~photons~cm$^{-2}$~s$^{-1}$, whereas the entire
Pulse~2 input above 10~keV supplies only
$33.56$~photons~cm$^{-2}$~s$^{-1}$. Scattering alone
must therefore bring softer photons into the band.
In the best model, 34.9\% of the photons escaping at
10--100~keV entered below 10~keV. Photoelectric absorption
could remove these photons before they gain energy.

\subsection{Joint photoelectric absorption and Compton scattering}
\label{subsec:joint_compton_absorption}

We repeat the calculation with photoelectric absorption
and the three Pulse~1 EP-WXT limits in
Figure~\ref{fig:pulse1_spectrum}. In each region a fraction
$q$ of the radial electron column is cold and stationary.
The remaining electrons form a fully ionized hot phase.
Both phases scatter photons, but only the cold phase
contributes to photoelectric absorption. With the 10\%
opacity reduction adopted for Pulse~1,
\begin{equation}
N_{\rm H,scr}=\frac{\tau_{\rm T}}{1.2\sigma_{\rm T}},
\qquad N_{\rm H,eff}=0.9qN_{\rm H,scr}.
\label{eq:joint_phase_columns}
\end{equation}
We test uniformly mixed phases and a layered geometry
with a hot inner region spanning 80\% of the radial
thickness. In the latter case the bulk speed reaches
$\beta_{\rm s}c$ at the edge of the hot region.
At each step we evaluate the local scattering and
absorption rates at the current photon energy.

We minimize the same 10--1000~keV residual while requiring
the summed soft X-ray flux to satisfy all three limits.
For each region we apply Galactic and host-galaxy
absorption at the escape energy and compute the band
averages as in Section~\ref{sec:application}. We add
twice the estimated Monte Carlo standard error to each
regional band average before taking the weighted sum.

\begin{figure}[!htbp]
\centering
\includegraphics[width=\columnwidth]{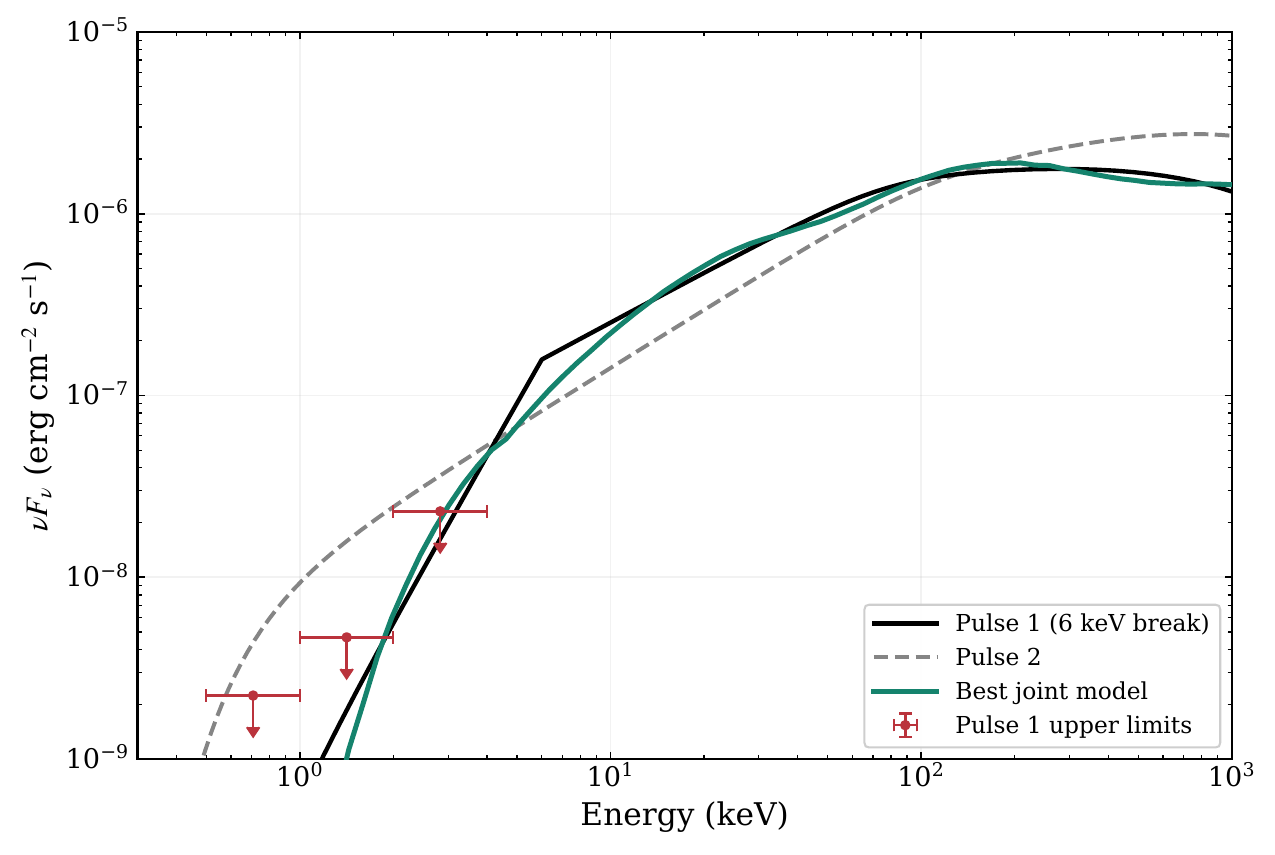}
\caption{Joint absorption and Compton scattering of the
fixed Pulse~2 incident spectrum. The black curve shows
the Pulse~1 CSBPL spectrum with an illustrative 6~keV
break and $F_\nu\propto\nu^2$ below the break. The gray
dashed curve is the full Pulse~2 CSBPL spectrum, and the
green curve is the best joint-transfer model. All curves
include the same Galactic and host-galaxy absorption.
Red arrows mark the Pulse~1 EP-WXT limits
\citep{2026arXiv260114137L}. Horizontal bars span the
energy bins. The 6~keV break is shown for comparison
only and is not imposed in the optimization.}
\label{fig:joint_compton_spectra}
\end{figure}

The maximum fractional deviation from Pulse~1 is 10.2\%
over 10--1000~keV (Figure~\ref{fig:joint_compton_spectra}).
The predicted band averages are 0.0025, 0.361, and 0.991
times the EP-WXT limits at 0.5--1, 1--2, and 2--4~keV,
respectively. The numerical margin brings the last ratio
to unity, so the agreement in this band is sensitive to
the digitized upper limit.

All seven selected regions have a hot core and a cold
outer layer (Table~\ref{tab:joint_regions}). Their
incident-flux-weighted mean column,
$\sum_j f_jN_{{\rm H,scr},j}=7.0\times10^{24}$~cm$^{-2}$,
is 9.3 times the Pulse~1 reference column in
Table~\ref{tab:model_comparison}. Only 0.37\%--8.0\%
of each column is cold. We have not tested whether the
hot phase can maintain the assumed temperature and
ionization or whether the joint model preserves the
pulse width. Both pulse comparisons neglect pair production
and secondary emission.

\begin{table}[!htbp]
\centering
\caption{Regions contributing to the joint model in
Figure~\ref{fig:joint_compton_spectra}.}
\label{tab:joint_regions}
\begin{tabular}{ccccc}
\hline
$\tau_{\rm T}$ & $kT_e$ (keV) & $\beta_{\rm s}$ & $q$ & $f_j$ \\
\hline
1.5 & 100 & 0.3 & 0.029936 & 0.10523\\
1.5 & 100 & 0.3 & 0.079830 & 0.31808\\
12 & 3 & 0.0 & 0.003742 & 0.10518\\
12 & 10 & 0.0 & 0.003742 & 0.21165\\
5 & 50 & 0.0 & 0.023949 & 0.07085\\
8 & 20 & 0.0 & 0.005613 & 0.04649\\
3 & 100 & 0.3 & 0.039915 & 0.14251\\
\hline
\end{tabular}
\par\smallskip
\begin{minipage}{0.85\textwidth}
\footnotesize
Note.---The temperature and outer bulk speed refer to the
hot core ($r<0.8R$). The cold layer contains a fraction
$q$ of the radial column. Each region receives a fraction
$f_j$ of the incident photon flux.
\end{minipage}
\end{table}


\end{document}